\documentclass[11pt]{article}
\usepackage[utf8]{inputenc}
\usepackage{amsmath,amssymb,amsthm}
\usepackage[margin=1in]{geometry}
\usepackage{enumitem}
\usepackage{booktabs}
\usepackage{graphicx}
\usepackage[hidelinks]{hyperref}

\newtheorem{theorem}{Theorem}
\newtheorem{lemma}{Lemma}
\newtheorem{proposition}{Proposition}
\newtheorem{corollary}{Corollary}
\theoremstyle{definition}
\newtheorem{definition}{Definition}
\theoremstyle{remark}
\newtheorem{remark}{Remark}

\newcommand{\Cmax}{C_{\max}}
\newcommand{\OPT}{\mathrm{OPT}}
\newcommand{\pmax}{p_{\max}}
\newcommand{\pmin}{p_{\min}}
\newcommand{\LL}{\textsf{LL}}
\newcommand{\LC}{\textsf{LC}}
\newcommand{\LR}{\textsf{LR}}
\newcommand{\ub}{U}

\title{Approximation Algorithms for Minimizing the Makespan in\\ Distributed Proportionate Flow Shops}
\author{Dvir Shabtay\\
\small Department of Industrial Engineering and Management\\
\small Ben-Gurion University of the Negev, Beer Sheva, Israel\\
\small ORCID: \url{https://orcid.org/0000-0002-2709-599X}
\and
Baruch Mor\\
\small The Department of Economics and Business Administration\\
\small Ariel University, Ariel, Israel\\
\small ORCID: \url{https://orcid.org/0000-0002-6909-8160}
\and
Gur Mosheiov\\
\small School of Business Administration, The Hebrew University, Jerusalem, Israel\\
\small Lev Academic Center, Jerusalem, Israel\\
\small ORCID: \url{https://orcid.org/0000-0002-9052-9375}
}

\date{}

\begin{document}
\maketitle

\begin{abstract}
We study the distributed proportionate flow shop problem, in which $n$ jobs are assigned to $k$ identical flow shops with $m$ machines each, and every job has the same processing time on all machines. The makespan of a flow shop equals its total processing time plus $m-1$ times its longest processing time, so the problem reduces to an assignment problem combining a load term with a bottleneck term. It generalizes $P\,||\,\Cmax$, and we show it is NP-hard for $k=2$ and strongly NP-hard when $k$ is part of the input, for every fixed $m$. We analyze list scheduling algorithms that assign each job to a flow shop with the least load, the least current makespan, or the least resulting makespan. With arbitrary ordering, the load and resulting-makespan rules retain Graham's tight bound $2-\frac1k$, whereas the current-makespan rule deteriorates to $1+\bigl(2-\frac1m\bigr)\bigl(1-\frac1k\bigr)$. With LPT ordering, all three rules are $\bigl(1+\bigl(1-\frac1m\bigr)\bigl(1-\frac1k\bigr)\bigr)$-approximations. Enumerating the leading job of each flow shop yields a $\bigl(1+\frac1{m+2}\bigl(1-\frac1k\bigr)\bigr)$-approximation, and a MULTIFIT-type algorithm achieves $1+\frac1{m+1}\bigl(1-\frac1k\bigr)$ for $k\ge3$ and $1+\frac1{2(m+2)}$ for $k=2$; both ratios tend to $1$ as $m\to\infty$. On $1800$ random instances, the MULTIFIT-type algorithm is within $0.17\%$ of the optimum on average and optimal on $71\%$ of them.

\end{abstract}

\section{Introduction}

Manufacturing has shifted away from the single-factory paradigm towards distributed production. A firm now operates several plants, often in different locations. The motivation is to be closer to customers and suppliers, to increase capacity and flexibility, and to reduce production costs and risks. In such an environment, production involves two interdependent decisions:
\begin{itemize}
\item \emph{assignment decisions}, which determine the factory in which each job is processed; and
\item \emph{scheduling decisions}, which determine the exact time interval in which each operation is processed within each factory.
\end{itemize}
The two decisions interact: the best assignment depends on how well each factory can sequence the jobs it receives, and the best sequence in a factory depends on which jobs are assigned to it. When the jobs require multi-stage processing, every factory is itself a flow shop. Classical parallel machine models then no longer apply, because they treat each factory as a single machine. This gives rise to the distributed permutation flow shop scheduling problem (DPFSP), introduced by Naderi and Ruiz~\cite{NaderiRuiz2010}. In this problem, $n$ jobs are processed in $k$ identical factories, each of which is a flow shop with $m$ machines, and the objective is typically to minimize the makespan over all factories. Following the three-field notation of Graham et al.~\cite{GrahamEtAl1979}, we refer to this problem as $Pk(Fm)\,||\,\Cmax$.

Since its introduction, the DPFSP and its many variants have attracted considerable attention, and the vast majority of this literature develops constructive heuristics and metaheuristics and evaluates them computationally. Algorithms with provable worst-case performance guarantees, in contrast, are scarce. This is not surprising: the DPFSP contains the single-factory flow shop problem $Fm\,||\,\Cmax$, which is already strongly NP-hard for $m\ge3$~\cite{GareyJohnsonSethi1976}, together with an additional assignment layer. The worst-case analysis therefore has to deal simultaneously with a hard sequencing problem inside each factory and a hard partitioning problem across factories. In this paper we identify a natural special case in which the sequencing layer disappears, so that the combinatorial core of the assignment decision can be studied analytically, and we ask how much of the classical theory of load balancing carries over to it.

\paragraph{Proportionate flow shops.}
A flow shop is \emph{proportionate} if the processing time of each job is the same on all machines. We denote by $p_j$ the processing time of job $j$ on each machine. Proportionate flow shops model production lines in which the work content of a job is determined by an attribute of the job itself, such as its size or quantity, rather than by the stage. This is the case, for example, when the stages of a line are balanced so that each operation of a job takes roughly the same time. In flow shop scheduling, a \emph{permutation schedule} is a schedule in which the jobs are processed in the same order on all $m$ machines. A key structural property of a proportionate flow shop with $m$ machines is that every permutation schedule minimizes the makespan. In fact, every permutation schedule of a set $J'$ of jobs has the same (optimal) makespan
\begin{equation}\label{eq:pfs}
\Cmax(J') = P(J') + (m-1)\,\pmax(J'),
\end{equation}
where $P(J')$ and $\pmax(J')$ denote the total and the maximal processing time of the jobs in $J'$, respectively~\cite{Pinedo2022}. In words, the longest job acts as a bottleneck: it is paid once on each of the $m-1$ machines other than the one on which the total work is counted, while all other jobs contribute only their processing time. Consequently, within each factory the sequencing decision is trivial, and the whole difficulty of the distributed problem lies in the assignment of jobs to factories.

\paragraph{The distributed proportionate flow shop.}
We consider a distributed flow shop scheduling problem that involves a set $J$ of $n$ jobs and $k$ identical proportionate flow shops operating in parallel, each consisting of $m$ machines. The processing time of job $j$, denoted by $p_j>0$, is identical on all machines. A solution is a partition $\pi=\{J_1,\dots,J_k\}$ of $J$ into $k$ pairwise disjoint (possibly empty) subsets, where the jobs in $J_\ell$ are processed in flow shop $\ell\in[k]:=\{1,\ldots,k\}$. We write
\[
L_\ell := P(J_\ell)=\sum_{j\in J_\ell}p_j
\qquad\text{and}\qquad
\pmax(J_\ell)=\max_{j\in J_\ell}p_j,
\]
both equal to $0$ if $J_\ell=\emptyset$. The quantity $L_\ell$ is called the \emph{load} of flow shop $\ell$. By~\eqref{eq:pfs}, our objective is to find a partition $\pi=\{J_1,\dots,J_k\}$ minimizing
\begin{equation}\label{eq:obj}
\Cmax(\pi) := \max_{\ell\in[k]} \{\Cmax(J_\ell)\} = \max_{\ell\in[k]} \bigl\{P(J_\ell)+(m-1)\,\pmax(J_\ell)\bigr\}.
\end{equation}
Using the three-field notation, we refer to this problem as $Pk(Fm)\,|\,\mathit{prop}\,|\,\Cmax$, and we denote the optimal value by $\OPT$. Throughout, $\pmax$ and $\pmin$ denote the largest and the smallest processing time in the instance.

The makespan $\Cmax(J_\ell)$ of flow shop $\ell$ in~\eqref{eq:obj} combines an additive term with a bottleneck term that depends only on its longest job. These two terms pull in opposite directions. The additive term calls for spreading the work evenly among the flow shops. The bottleneck term, on the other hand, rewards grouping long jobs together, since a flow shop pays $(m-1)\pmax$ only once. The following small example illustrates the tension. Let $k=2$ and $m=3$, and consider two jobs of length $1$ and six jobs of length $\frac12$. Balancing the loads puts one long job and three short jobs on each flow shop, and each flow shop has makespan $\frac52+2\cdot1=\frac92$. Grouping the two long jobs on one flow shop gives makespans $2+2\cdot1=4$ and $3+2\cdot\frac12=4$, which is better, although the loads are unbalanced ($2$ versus $3$). This tension is precisely what distinguishes the problem from classical load balancing, and it is what makes several natural list scheduling rules behave differently from their classical counterparts, as our analysis shows.

\paragraph{Approximation algorithms.}
Since the problem is NP-hard (Theorem~\ref{thm:hardness}), we study approximation algorithms. For an algorithm $H$ and an instance $I$, let $\Cmax(\pi_H(I))$ denote the makespan of the solution produced by $H$, and let $\OPT(I)$ denote the optimal makespan.

\begin{definition}\label{def:approx}
Let $\rho\ge1$. An algorithm $H$ is a \emph{$\rho$-approximation algorithm} if it runs in polynomial time and
\[
\Cmax(\pi_H(I))\le\rho\cdot\OPT(I)\qquad\text{for every instance } I.
\]
The \emph{approximation ratio} (or \emph{worst-case ratio}) of $H$ is $\sup_I\Cmax(\pi_H(I))/\OPT(I)$, the smallest $\rho$ for which $H$ is a $\rho$-approximation algorithm.
\end{definition}

A bound $\rho$ on the approximation ratio is \emph{tight} if the ratio of $H$ equals $\rho$, and \emph{asymptotically tight} if there is a family of instances $\{I_\varepsilon\}$ with $\Cmax(\pi_H(I_\varepsilon))/\OPT(I_\varepsilon)\to\rho$; in this case no smaller bound holds. A lower bound on the approximation ratio is established by a single instance, or a family of instances, with the stated ratio. When a bound depends on a parameter such as $m$, we say that it is asymptotically tight as $m\to\infty$ if the ratio of upper to lower bound tends to $1$. Finally, a \emph{polynomial-time approximation scheme} (PTAS) is a family of algorithms that contains, for every fixed $\varepsilon>0$, a $(1+\varepsilon)$-approximation algorithm whose running time is polynomial in the input size; it is a \emph{fully polynomial-time approximation scheme} (FPTAS) if the running time is also polynomial in $1/\varepsilon$.

\paragraph{$P\,||\,\Cmax$ as a special case.}
When $m=1$, every flow shop consists of a single machine, the bottleneck term in~\eqref{eq:pfs} vanishes, and $\Cmax(J_\ell)=P(J_\ell)$. The distributed proportionate flow shop problem then coincides with the classical problem of minimizing the makespan on $k$ identical parallel machines, $P\,||\,\Cmax$. Hence the distributed proportionate flow shop problem generalizes $P\,||\,\Cmax$, and the case $m=1$ is a natural benchmark for approximation. For $P\,||\,\Cmax$, Graham proved two classical results:
\begin{itemize}
\item list scheduling, which assigns each job to a least loaded machine, is a $\bigl(2-\frac1k\bigr)$-approximation~\cite{Graham1966};
\item with the jobs in longest processing time (LPT) order, the same rule is a $\bigl(\frac43-\frac1{3k}\bigr)$-approxi\-mation~\cite{Graham1969}.
\end{itemize}
These two results are the starting point of a rich theory, surveyed in Section~\ref{sec:related}, that culminated in approximation schemes~\cite{HochbaumShmoys1987,AlonEtAl1998,Jansen2010}. A guiding question of this paper is therefore which of the classical guarantees survive when every machine is replaced by a proportionate flow shop with $m$ machines, and how the guarantees depend on $m$. Since $m=1$ is a special case, no algorithm can do better on our problem than on $P\,||\,\Cmax$; the question is how much worse it can do, and whether the additional structure of the bottleneck term can be exploited.

\paragraph{Our contribution.}
We first show that the problem is NP-hard for $k=2$ and strongly NP-hard when $k$ is part of the input, for every fixed $m\ge1$, so that the hardness does not stem from the degenerate case $m=1$ alone. We then analyze six list scheduling algorithms, which differ in two respects:
\begin{itemize}
\item the order of the jobs, which is either arbitrary or LPT; and
\item the assignment rule, which sends each job to a flow shop with the least load (\LL), the least current makespan (\LC), or the least resulting makespan (\LR).
\end{itemize}
All three rules coincide with Graham's rule when $m=1$, but they differ for $m\ge2$ in how they account for the bottleneck term. Finally, we enumerate the \emph{leading job} of each flow shop, the job with the maximal processing time in each flow shop. This partitions the problem into $\binom{n-1}{k-1}=O(n^{k-1})$ restricted subproblems, which we solve by list scheduling with LPT ordering and eligibility constraints. Our results are summarized in Table~\ref{tab:summary}.

\begin{table}[ht]
\centering\small
\renewcommand{\arraystretch}{1.35}
\begin{tabular}{@{}llll@{}}
\toprule
Algorithm & Upper bound ($m\ge2$) & Lower bound & Reference\\
\midrule
$H_1$: arbitrary, \LL & $2-\frac1k$ & $2-\frac1k$ (every $m$) & Thm.~\ref{thm:H1H3}\\
$H_3$: arbitrary, \LR & $2-\frac1k$ & $2-\frac1k$ (every $m$) & Thm.~\ref{thm:H1H3}\\
$H_4$: arbitrary, \LC & $1+\bigl(2-\frac1m\bigr)\bigl(1-\frac1k\bigr)$ & $R(k,m)\to 3-\frac2k$ & Thm.~\ref{thm:H4}, Prop.~\ref{prop:H4lb}\\
$H_2$: LPT, \LL & $1+\bigl(1-\frac1m\bigr)\bigl(1-\frac1k\bigr)$ & same (every $m$) & Thms.~\ref{thm:LPTupper}, \ref{thm:LPTlower}\\
$H_5=H_6$: LPT, \LR\ / \LC & $1+\bigl(1-\frac1m\bigr)\bigl(1-\frac1k\bigr)$ & $G(k,m)\to 2-\frac1k$ & Thms.~\ref{thm:LPTupper}, \ref{thm:LPTlower}\\
\quad $k=2$ & $1+\frac{m-1}{2(m+1)}$ & same & Thms.~\ref{thm:LPTupper}, \ref{thm:LPTlower}\\
Enumeration + makespan balancing & $1+\frac1{m+2}\bigl(1-\frac1k\bigr)$ & $1+\frac1{3m+4}$ & Thm.~\ref{thm:enumC}, Prop.~\ref{prop:enumlb}\\
Enumeration + load balancing & $1+\bigl(1-\frac1m\bigr)\bigl(1-\frac1k\bigr)$ & same (every $m$) & Thm.~\ref{thm:enumL}\\
MF (bisection + first fit), $k\ge3$ & $1+\frac1{m+1}\bigl(1-\frac1k\bigr)$ & $1+\frac1{3m+5}$ & Thm.~\ref{thm:MF}, Prop.~\ref{prop:MFlb}\\
\quad $k=2$ & $1+\frac1{2(m+2)}$ & $1+\frac1{3m+5}$ & Thm.~\ref{thm:MF}, Prop.~\ref{prop:MFlb}\\
\bottomrule
\end{tabular}
\caption{Summary of the approximation results. All lower bounds are asymptotic, i.e., they are approached arbitrarily closely by a family of instances. For $m=1$, all upper bounds reduce to Graham's bounds $2-\frac1k$ (arbitrary order) and $\frac43-\frac1{3k}$ (LPT order).}
\label{tab:summary}
\end{table}

For arbitrary order, balancing loads or resulting makespans retains Graham's tight bound $2-\frac1k$ for every $m$. Balancing current makespans, however, deteriorates to $1+\bigl(2-\frac1m\bigr)\bigl(1-\frac1k\bigr)$, which tends to $3-\frac2k$, and this is tight as $m\to\infty$. The reason is that the current makespan ignores the increase of the bottleneck term caused by a job that becomes the longest job on its flow shop. LPT ordering yields $1+\bigl(1-\frac1m\bigr)\bigl(1-\frac1k\bigr)$ for each of the three rules. Under LPT ordering, the \LR\ and \LC\ rules produce exactly the same solution, and for $k=2$ they are strictly better than the \LL\ rule. For every rule, however, the benefit of LPT vanishes as $m$ grows, because the bottleneck term dominates. To overcome this, we enumerate the leading jobs of the flow shops and obtain a $\bigl(1+\frac{1}{m+2}\bigl(1-\frac1k\bigr)\bigr)$-approximation in $O(n\log n+kn^k)$ time. Unlike the list scheduling bounds, this ratio improves with $m$, and it tends to~$1$ as $m\to\infty$. Interestingly, the improvement requires makespan balancing within each subproblem: combined with load balancing, enumeration does not improve on plain LPT list scheduling in the worst case. Finally, we show that a MULTIFIT-type algorithm, which searches for a target makespan and fills the flow shops one after the other with the longest jobs, achieves a ratio of $1+\frac1{m+1}\bigl(1-\frac1k\bigr)$ for $k\ge3$ and $1+\frac1{2(m+2)}$ for $k=2$, with running time polynomial in $k$. Its analysis rests on a \emph{leading-job domination} lemma: unless the target is already close to $\OPT$, the leading jobs chosen by the algorithm are not longer than those of an optimal solution.

On the methodological side, all our upper bounds rest on a small set of tools that we state once: a reduction to \emph{critical} instances, in which the last job determines the makespan; a single estimate of the makespan of the flow shop that receives this job; and one family of bad instances, consisting of one long job and many short ones, which shows tightness for several algorithms at once. We believe these tools are useful for other distributed scheduling models in which the cost of a factory depends on both the total work and the longest job.

Our algorithms complement the approximation schemes known for parallel flow shops (Section~\ref{sec:related}). These schemes apply to our problem when $k$ and $m$ are fixed, or when $m=2$, but they rely on dynamic programming, enumeration of the schedules of large jobs, or linear programming, and their running times are polynomials whose degree depends on $1/\varepsilon$ or on the number of flow shops. In contrast, our algorithms are simple greedy rules that are used in practice, run in $O(n\log n)$ or $O(n\log n+kn^k)$ time, and come with explicit, mostly tight, guarantees for every $m$ and $k$. In particular, for $m\ge3$ and $k$ part of the input, we are not aware of earlier approximation guarantees for this special case.

\paragraph{Organization.}
Section~\ref{sec:related} reviews the related literature. Section~\ref{sec:prelim} presents the complexity result, the lower bounds, and a set of general tools that are used repeatedly in the analysis: a reduction to critical instances, a basic upper bound for list scheduling algorithms, and a family of instances that shows tightness for several algorithms. Section~\ref{sec:arbitrary} analyzes list scheduling with arbitrary ordering, Section~\ref{sec:LPT} analyzes LPT ordering, Section~\ref{sec:enum} presents the enumeration-based algorithms, Section~\ref{sec:multifit} presents the MULTIFIT-type algorithm, and Section~\ref{sec:experiments} reports computational experiments. Section~\ref{sec:conclusion} concludes.

\section{Related literature}\label{sec:related}

\paragraph{Distributed and multi-factory scheduling.}
Multi-factory scheduling problems combine the assignment of jobs to factories with the scheduling of the jobs within each factory; see the survey of Behnamian and Fatemi Ghomi~\cite{BehnamianGhomi2016}. The DPFSP was introduced by Naderi and Ruiz~\cite{NaderiRuiz2010}, who proposed mixed integer programming formulations and constructive heuristics, and it has since become one of the most studied distributed scheduling models. The literature covers a large number of variants, including different objectives, additional constraints within the factories, and non-identical factories; see the review and classification of P\'erez-Gonz\'alez and Framinan~\cite{PerezGonzalezFraminan2024}. The prevailing solution approaches are constructive heuristics and metaheuristics, with iterated greedy algorithms as a prominent and successful example~\cite{RuizPanNaderi2019}. These methods are evaluated on benchmark instances, and to the best of our knowledge they do not come with worst-case performance guarantees.

\paragraph{Parallel flow shops.}
The same assignment-plus-sequencing structure has been studied in the theoretical scheduling literature under the name \emph{parallel (identical) flow shops}, mostly for two-stage flow shops. In the parallel two-stage flow shop problem, each job is processed on one of $k$ identical two-machine flow shops, and the jobs assigned to each flow shop are sequenced optimally by Johnson's rule~\cite{Johnson1954}. The problem was studied as early as Kovalyov~\cite{Kovalyov1985}, who gave a fully polynomial-time approximation scheme (FPTAS) for a fixed number of flow shops; He, Kusiak and Artiba~\cite{HeKusiakArtiba1996} described an application in glass manufacturing, formulated it as a mixed integer program and proposed a heuristic; and Vairaktarakis and Elhafsi~\cite{VairaktarakisElhafsi2000} gave a pseudo-polynomial algorithm for two flow shops. Zhang and van de Velde~\cite{ZhangVandeVelde2012} presented the first approximation algorithms with fixed worst-case ratios, $\frac32$ for two flow shops and $\frac{12}7$ for three, by cutting the Johnson sequence into parts. Dong et al.~\cite{DongEtAl2017} gave an FPTAS for every fixed number of flow shops. When the number of flow shops is part of the input, Wu and Chen~\cite{WuChen2018} obtained a $(2+\varepsilon)$-approximation, and Dong et al.~\cite{DongEtAl2020} obtained a polynomial-time approximation scheme (PTAS), which is best possible because the problem is strongly NP-hard. For more than two stages, Tong et al.~\cite{TongEtAl2018} gave a PTAS when both the number of flow shops and the number of stages are fixed.

A proportionate flow shop with $m$ machines is a special case of an $m$-stage flow shop, so these results apply to our problem: there is an FPTAS when $m=2$ and $k$ is fixed~\cite{Kovalyov1985,DongEtAl2017}, a PTAS when $m=2$ and $k$ is part of the input~\cite{DongEtAl2020}, and a PTAS when both $k$ and $m$ are fixed~\cite{TongEtAl2018}. To the best of our knowledge, the approximability of the case $m\ge3$ with $k$ part of the input is open even for proportionate flow shops. 

\paragraph{Proportionate flow shops.}
Proportionate flow shops have been studied since the early 1980s; see Ow~\cite{Ow1985}, the textbook of Pinedo~\cite{Pinedo2022}, and the review of Panwalkar, Smith and Koulamas~\cite{PanwalkarSmithKoulamas2013}, which covers the broader class of ordered flow shops. The makespan identity~\eqref{eq:pfs} makes many single-shop problems tractable or amenable to sharp analysis, and the model has been extended in many directions, including controllable processing times~\cite{ChengShakhlevich1999,Shabtay2026}, batching machines~\cite{HertrichEtAl2020}, due-date related objectives with job rejection~\cite{MorMosheiovShabtay2021}, two-agent models~\cite{YingEtAl2024}, and just-in-time objectives on multiple machines~\cite{GawiejnowiczHalman2025}. To the best of our knowledge, the only study addressing the distributed proportionate flow shop problem is by Mor and Shapira~\cite{MorShapira2022}. Their work focuses on developing a pseudo-polynomial-time algorithm, whereas our research focuses on designing practical approximation algorithms based on simple job-machine assignment rules.

\paragraph{Load balancing and list scheduling.}
For $P\,||\,\Cmax$, Graham's analyses of list scheduling~\cite{Graham1966} and of LPT~\cite{Graham1969} are the classical starting points. The MULTIFIT algorithm of Coffman, Garey and Johnson~\cite{CoffmanGareyJohnson1978} improves on LPT by a bin-packing based search. Hochbaum and Shmoys~\cite{HochbaumShmoys1987} gave a PTAS, and efficient PTASs were later obtained by Alon et al.~\cite{AlonEtAl1998} and Jansen~\cite{Jansen2010}. Our problem adds to the load a bottleneck term that depends only on the longest job of each flow shop. Cost functions of this type, which combine a sum and a maximum, interpolate between the two classical batching models: in serial batching the processing time of a batch is the sum of the processing times of its jobs, whereas in parallel batching it is the maximum~\cite{LeeUzsoyMartinVega1992}. In our model, the makespan of a flow shop is the sum plus $m-1$ times the maximum, so the weight of the parallel-batching component grows with $m$. This is the reason why the behavior of list scheduling changes with $m$: for $m=1$ only the sum matters, whereas for large $m$ the maximum dominates.

\section{Preliminaries}\label{sec:prelim}

\subsection{Basic observations}

When $n\le k$, assigning each job to a different flow shop is optimal, since every solution has makespan at least $m\pmax$ (see Lemma~\ref{lem:LB} below), and this solution attains it. Hence, from now on we assume that $n>k$, unless stated otherwise.

\begin{lemma}\label{lem:nonempty}
For every instance with $n>k$ jobs, there exists an optimal solution in which every flow shop is assigned at least one job.
\end{lemma}
\begin{proof}
Let $\pi$ be an optimal solution with the minimum number of empty flow shops, and assume that flow shop $\ell'$ is empty. Since $n>k$, some flow shop $\ell$ holds at least two jobs. Move any job $j\in J_\ell$ to $\ell'$. The makespan of $\ell$ does not increase, because both its load and its maximal processing time do not increase. The new makespan of $\ell'$ is $mp_j$, and
\[
mp_j \le P(J_\ell)+(m-1)\pmax(J_\ell)=\Cmax(J_\ell),
\]
since $P(J_\ell)\ge p_j$ and $\pmax(J_\ell)\ge p_j$. Hence the makespan does not increase, and the new optimal solution has fewer empty flow shops, a contradiction.
\end{proof}

\subsection{Computational complexity}

For $m=1$, our problem is $P\,||\,\Cmax$, which is NP-hard for every fixed $k\ge2$ (by a reduction from \textsc{Partition}) and strongly NP-hard when $k$ is part of the input (by a reduction from \textsc{3-Partition})~\cite{GareyJohnson1979}. We next show that these hardness results do not stem from the degenerate case $m=1$ alone.

\begin{theorem}\label{thm:hardness}
For every fixed $m\ge1$, problem $Pk(Fm)\,|\,\mathit{prop}\,|\,\Cmax$ is NP-hard for $k=2$ and strongly NP-hard when $k$ is part of the input.
\end{theorem}
\begin{proof}
We reduce the decision version of $P\,||\,\Cmax$ to the decision version of our problem. Consider an instance of $P\,||\,\Cmax$ with $k$ machines, a set $[n]$ of jobs with positive integer processing times $p_1,\dots,p_n$, and a threshold $T$; the question is whether there is a partition $\{J_1,\dots,J_k\}$ of $[n]$ with $P(J_\ell)\le T$ for every $\ell\in[k]$. Let $B=T+1$. We construct an instance of $Pk(Fm)\,|\,\mathit{prop}\,|\,\Cmax$ with $k$ flow shops, each with $m$ machines, and $n+k$ jobs: the $n$ \emph{small} jobs $j\in[n]$ with processing times $p_j$, and $k$ \emph{big} jobs $n+1,\dots,n+k$ with processing time $B$ each. The threshold is $mB+T$. The construction is polynomial, and all numbers are bounded by a polynomial in the numbers of the original instance; hence the reduction preserves both NP-hardness for $k=2$ and strong NP-hardness when $k$ is part of the input.

$(\Rightarrow)$ Let $\{J_1,\dots,J_k\}$ be a partition with $P(J_\ell)\le T$ for every $\ell$. Define $J'_\ell=J_\ell\cup\{n+\ell\}$. Since $p_j\le T<B$ for every small job, $\pmax(J'_\ell)=B$, and by~\eqref{eq:pfs}
\[
\Cmax(J'_\ell)=B+P(J_\ell)+(m-1)B\le mB+T\qquad\text{for every }\ell\in[k].
\]

$(\Leftarrow)$ Let $\{J'_1,\dots,J'_k\}$ be a solution with makespan at most $mB+T$. If some $J'_\ell$ contains two big jobs, then $\Cmax(J'_\ell)\ge 2B+(m-1)B=(m+1)B>mB+T$, a contradiction. Hence each flow shop holds exactly one big job, and without loss of generality big job $n+\ell$ is in $J'_\ell$. Let $J_\ell=J'_\ell\setminus\{n+\ell\}$ be the set of small jobs in flow shop $\ell$. Then $\pmax(J'_\ell)=B$ and
\[
mB+P(J_\ell)=\Cmax(J'_\ell)\le mB+T,
\]
so $P(J_\ell)\le T$ for every $\ell$, and $\{J_1,\dots,J_k\}$ is a yes-certificate for the $P\,||\,\Cmax$ instance.
\end{proof}

\subsection{Lower bounds}

\begin{lemma}\label{lem:LB}
Let $\delta$ be a permutation of the jobs in non-increasing order of processing times. Accordingly, $p_{\delta(1)}\ge p_{\delta(2)}\ge\dots\ge p_{\delta(n)}$. Then
\begin{align*}
\OPT &\ge LB_1 := \frac{P(J)}{k}+\frac{(m-1)\bigl(\pmax+(k-1)\pmin\bigr)}{k}\qquad (n>k),\\
\OPT &\ge LB_2 := m\pmax,\\
\OPT &\ge LB_3 := mp_{\delta(k)}+p_{\delta(k+1)}\qquad (n>k).
\end{align*}
\end{lemma}
\begin{proof}
Let $\pi^*=\{J^*_1,\dots,J^*_k\}$ be an optimal solution. For every $\ell\in[k]$ we have $\OPT\ge\Cmax(J^*_\ell)=P(J^*_\ell)+(m-1)\pmax(J^*_\ell)$. Summing these $k$ inequalities yields
\begin{equation}\label{eq:sumLB}
k\,\OPT\ge \sum_{\ell\in[k]}P(J^*_\ell)+(m-1)\sum_{\ell\in[k]}\pmax(J^*_\ell)=P(J)+(m-1)\sum_{\ell\in[k]}\pmax(J^*_\ell).
\end{equation}
The last equality in~(\ref{eq:sumLB}) can be justified as follows. The fact that any of the jobs is assigned to one of the flow shops, leads to the fact that $\sum_{\ell \in [k]}\pmax(J^*_\ell)=P(J)$. As we consider only instances with $n>k$, there exists an optimal solution such that every flow shop is nonempty by Lemma~\ref{lem:nonempty}. The longest job in the instance will be assigned to one of the flow shops, while the maximal processing time on either one of the other flow shops is at least $\pmin$, which gives $LB_1$. The flow shop that holds a longest job has makespan at least $m\pmax$, which gives $LB_2$. Finally, by the pigeonhole principle, two of the $k+1$ longest jobs $\delta(1),\dots,\delta(k+1)$ share a flow shop. The longer of the two has processing time at least $p_{\delta(k)}$, and the shorter has processing time at least $p_{\delta(k+1)}$. Hence, that flow shop has makespan at least $mp_{\delta(k)}+p_{\delta(k+1)}$, which gives $LB_3$.
\end{proof}

\subsection{List scheduling algorithms}

All the algorithms in Sections~\ref{sec:arbitrary} and~\ref{sec:LPT} are \emph{list scheduling} algorithms: the jobs are arranged in a list and assigned one by one, in the order of the list, to the flow shops. When job $j$ is considered, let $J_\ell$ denote the set of jobs already assigned to flow shop $\ell$. We use three assignment rules:
\begin{itemize}
\item \LL\ (\emph{least load}): assign $j$ to a flow shop minimizing the load $P(J_\ell)$;
\item \LC\ (\emph{least current makespan}): assign $j$ to a flow shop minimizing $C_\ell:=\Cmax(J_\ell)=P(J_\ell)+(m-1)\pmax(J_\ell)$;
\item \LR\ (\emph{least resulting makespan}): assign $j$ to a flow shop minimizing
\[
\Cmax(J_\ell\cup\{j\})=P(J_\ell)+p_j+(m-1)\max\{\pmax(J_\ell),p_j\}.
\]
\end{itemize}
In all cases, ties are broken in favor of the smallest flow shop index. Combining these rules with an arbitrary list or with an LPT list ($p_1\ge p_2\ge\dots\ge p_n$, ties broken by index) yields the six algorithms
\[
\begin{array}{c|ccc}
 & \LL & \LR & \LC\\\hline
\text{arbitrary order} & H_1 & H_3 & H_4\\
\text{LPT order} & H_2 & H_5 & H_6
\end{array}
\]
For an algorithm $H$, we denote its solution on instance $I$ by $\pi_H(I)$ (or simply $\pi_H$).

For $m=1$ the three rules coincide, since $\Cmax(J_\ell)=P(J_\ell)$ and $\Cmax(J_\ell\cup\{j\})=P(J_\ell)+p_j$. Hence $H_1,H_3,H_4$ coincide with Graham's list scheduling, and $H_2,H_5,H_6$ coincide with Graham's LPT algorithm. The following simple observation is used repeatedly.

\begin{lemma}\label{lem:emptyfirst}
Each of the algorithms $H_1,\dots,H_6$ assigns a job to an empty flow shop whenever one exists. Consequently, if a job is assigned to a nonempty flow shop, then at that moment all $k$ flow shops are nonempty.
\end{lemma}
\begin{proof}
Let $j$ be the job under consideration. An empty flow shop has load $0$ and current makespan $0$, whereas every nonempty flow shop has positive load and positive current makespan; hence \LL\ and \LC\ prefer an empty flow shop. Under \LR, the resulting makespan of an empty flow shop is $mp_j$, whereas for a nonempty flow shop $\ell$ it is
\[
P(J_\ell)+p_j+(m-1)\max\{\pmax(J_\ell),p_j\}\ \ge\ P(J_\ell)+mp_j\ >\ mp_j .
\]
Hence \LR\ also prefers an empty flow shop.
\end{proof}

\subsection{Reduction to critical instances}

The upper bounds in this paper are all proved by the same first step, which we now state once. Consider an algorithm $H$ that first places a (possibly empty) fixed set of jobs on prescribed flow shops, and then processes the remaining jobs one by one in the order of a list, where the flow shop chosen for a job depends only on the current partial assignment and on the job itself. All list scheduling algorithms $H_1,\dots,H_6$ are of this form (with no pre-placed jobs), and so are the algorithms for the restricted subproblems of Section~\ref{sec:enum} (where the pre-placed jobs are the anchors).

\begin{definition}
An instance $I$ is \emph{critical} for $H$ if the last job of the list is assigned by $H$ to a flow shop that attains the makespan $\Cmax(\pi_H(I))$.
\end{definition}

Next, we show that to prove $H$ is a $\rho$-approximation algorithm, that is, $\mathrm{C}_{\max}(\pi_H(I)) \le \rho\,\mathrm{OPT}(I)$ for every instance $I$, it suffices to establish this inequality for critical instances alone. This lemma serves as the starting point for most of the approximation proofs that follow.

\begin{lemma}\label{lem:critical}
Let $I$ be an instance, let $\ell^*$ be a flow shop with $\Cmax(J_{\ell^*})=\Cmax(\pi_H(I))$. Let $t$ be the last job of the list assigned to $\ell^*$, and let $I_t$ be the instance obtained from $I$ by deleting all jobs that appear after $t$ in the list (the pre-placed jobs are kept). Then:
\begin{enumerate}[label=(\roman*)]
\item $H$ assigns the jobs of $I_t$ exactly as it assigns them in $I$;
\item $\Cmax(\pi_H(I_t))=\Cmax(\pi_H(I))$, and $I_t$ is critical for $H$;
\item $\OPT(I_t)\le\OPT(I)$, where $\OPT$ refers to the problem under consideration, provided that deleting jobs from a feasible solution keeps it feasible.
\end{enumerate}
In particular, $\Cmax(\pi_H(I_t))/\OPT(I_t)\ge\Cmax(\pi_H(I))/\OPT(I)$. Hence, to prove that $H$ is a $\rho$-approximation, it suffices to prove $\Cmax(\pi_H(I))\le\rho\,\OPT(I)$ for critical instances $I$. Moreover, if $H$ uses an LPT list, then so does $I_t$, and the last job of $I_t$ is a shortest job of the list of $I_t$.
\end{lemma}
\begin{proof}
(i) The choice for each job depends only on the jobs placed before it, and these are the same in $I$ and $I_t$. (ii) By (i), flow shop $\ell^*$ holds exactly the same jobs in $\pi_H(I_t)$ and in $\pi_H(I)$, since all its jobs precede or equal $t$ in the list. Every other flow shop holds a subset of the jobs it holds in $\pi_H(I)$, and the makespan~\eqref{eq:pfs} is monotone under taking subsets. Hence the makespan of $\pi_H(I_t)$ equals $\Cmax(J_{\ell^*})=\Cmax(\pi_H(I))$, and it is attained by $\ell^*$, which receives the last job $t$ of $I_t$. (iii) Deleting the jobs that follow $t$ from an optimal solution for $I$ yields a feasible solution for $I_t$ whose makespan is not larger, again by monotonicity. The last claim is immediate, since a prefix of a list sorted in LPT order is sorted in LPT order.
\end{proof}

\begin{remark}
Lemma~\ref{lem:critical} replaces the ``smallest counterexample'' arguments that are often used in the analysis of list scheduling. If the flow shop $\ell^*$ in a critical instance holds only the last job $t$ (and no pre-placed job), then $\Cmax(\pi_H)=mp_t\le m\pmax\le\OPT$ by Lemma~\ref{lem:LB}, and there is nothing to prove. For $H_1,\dots,H_6$, if $\ell^*$ holds at least two jobs, then by Lemma~\ref{lem:emptyfirst} all flow shops are nonempty when $t$ is assigned, so the critical instance has at least $k+1$ jobs, and the bounds $LB_1$ and $LB_3$ of Lemma~\ref{lem:LB} apply to it.
\end{remark}

\subsection{A basic upper bound and two consequences}

Most of our upper bounds follow from a single estimate of the makespan of the flow shop that receives the last job. For an instance $I$ and $0<p\le\pmax$ define
\begin{equation}\label{eq:U}
\ub(p):=\frac{P(J)-p}{k}+p+(m-1)\pmax .
\end{equation}
The interpretation is the following: if a job of length $p$ is added to a flow shop whose load is at most the average load $\frac{P(J)-p}{k}$ of the other jobs, then the resulting makespan is at most $\ub(p)$, since the maximal processing time of every flow shop is at most $\pmax$.

\begin{lemma}\label{lem:U}
For every instance and every $0<p\le\pmax$:
\begin{enumerate}[label=(\alph*)]
\item $\ub(p)\le\bigl(2-\frac1k\bigr)\OPT$;
\item $\ub(\pmin)\le\OPT+\bigl(1-\frac1k\bigr)\bigl[(m-1)\pmax-(m-2)\pmin\bigr]$.
\end{enumerate}
\end{lemma}
\begin{proof}
(a) Using $p\le\pmax$,
\[
\ub(p)=\frac{P(J)}{k}+(m-1)\pmax+\Bigl(1-\frac1k\Bigr)p\le\frac{P(J)}{k}+\Bigl(m-\frac1k\Bigr)\pmax
= LB_0+m\Bigl(1-\frac1k\Bigr)\pmax .
\]
Since $LB_0\le\OPT$ and $m\pmax=LB_2\le\OPT$ (Lemma~\ref{lem:LB}), we obtain $\ub(p)\le\OPT+\bigl(1-\frac1k\bigr)\OPT$.

(b) Subtracting $LB_1$ from $\ub(\pmin)$ gives
\begin{align*}
\ub(\pmin)-LB_1&=(m-1)\pmax\Bigl(1-\frac1k\Bigr)+\Bigl(1-\frac1k\Bigr)\pmin-\frac{(m-1)(k-1)}{k}\pmin\\
&=\Bigl(1-\frac1k\Bigr)\bigl[(m-1)\pmax-(m-2)\pmin\bigr],
\end{align*}
and the claim follows from $LB_1\le\OPT$.
\end{proof}

The bracket in Lemma~\ref{lem:U}(b) reappears in the analysis of $H_2$, of $H_5=H_6$ (Theorem~\ref{thm:LPTupper}), and of enumeration with load balancing (Theorem~\ref{thm:enumL}). The next lemma turns it into an approximation ratio once and for all.

\begin{lemma}\label{lem:closing}
Let $m\ge2$, $1\le q\le k$, and let $Z,B,a,b$ be reals with $B\le\OPT$, $0\le a\le\OPT/m$ and $b\ge0$. If
\[
Z\le B+\Bigl(1-\frac1q\Bigr)\bigl[(m-1)a-(m-2)b\bigr],
\]
then $Z\le\bigl(1+\bigl(1-\frac1m\bigr)\bigl(1-\frac1k\bigr)\bigr)\OPT$.
\end{lemma}
\begin{proof}
Since $m\ge2$ and $b\ge0$, we have $(m-1)a-(m-2)b\le(m-1)a\le\frac{m-1}{m}\OPT$. If the bracket is negative, then $Z\le B\le\OPT$ and there is nothing to prove. Otherwise, using $0\le1-\frac1q\le1-\frac1k$ and $B\le\OPT$,
\[
Z\le\OPT+\Bigl(1-\frac1k\Bigr)\Bigl(1-\frac1m\Bigr)\OPT. \qedhere
\]
\end{proof}

\subsection{A family of bad instances}

Several of our lower bounds use the same family of instances, in which one long job competes with many short ones. For $q\ge2$ let $\varepsilon=1/q$ and let $F_\varepsilon$ consist of one \emph{long} job of length $1$ and $N=m(k-1)q$ \emph{short} jobs of length $\varepsilon$, so that $P(J)=1+m(k-1)$. In all uses below, $\varepsilon<1$.

\begin{lemma}\label{lem:family}
For the instance $F_\varepsilon$:
\begin{enumerate}[label=(\roman*)]
\item $\OPT\le m+(m-1)\varepsilon$, and this value is attained by a solution in which the long job is alone on one flow shop.
\item If the short jobs are assigned one by one, each to a flow shop with the least load, starting from given initial loads, then at the end every flow shop that received at least one short job has load at most $L_{\min}+\varepsilon$, where $L_{\min}$ is the minimal final load.
\item Suppose that the short jobs are assigned first, by any rule that always selects a flow shop with the least load, and the long job is then assigned to a flow shop with the least load. Then the resulting makespan is at least $m+m\bigl(1-\frac1k\bigr)-\varepsilon$.
\item Suppose that the long job is placed first on some flow shop $\ell_1$, every other flow shop starts with load at most $\varepsilon$ (that is, empty or with a single short job), and the remaining short jobs are assigned one by one, each to a flow shop with the least load. If $m\ge2$, the resulting makespan is at least $m+(m-1)\bigl(1-\frac1k\bigr)-\varepsilon$.
\end{enumerate}
\end{lemma}
\begin{proof}
(i) Place the long job alone on one flow shop, which gives makespan $m$, and $mq$ short jobs on each of the other $k-1$ flow shops, which gives makespan $mq\varepsilon+(m-1)\varepsilon=m+(m-1)\varepsilon$.

(ii) Consider a flow shop $\ell$ and the last short job assigned to it. At that moment, the load of $\ell$ was minimal, hence at most the final minimal load $L_{\min}$, since loads never decrease. After the assignment, its load is at most $L_{\min}+\varepsilon$, and it does not change afterwards.

(iii) Starting from empty flow shops, the short jobs are assigned to least loaded flow shops, so every flow shop receives a short job and, by (ii), all loads lie in $[L_{\min},L_{\min}+\varepsilon]$. Hence $kL_{\min}+k\varepsilon\ge m(k-1)$, i.e., $L_{\min}\ge m\bigl(1-\frac1k\bigr)-\varepsilon$. The long job is placed on a least loaded flow shop, whose makespan becomes at least $L_{\min}+1+(m-1)\cdot1\ge m+m\bigl(1-\frac1k\bigr)-\varepsilon$.

(iv) We first show that $\ell_1$ receives a short job. Otherwise, at every assignment of a short job, the selected flow shop had load at most the load of $\ell_1$, which is $1$; hence every other flow shop ends with load at most $1+\varepsilon$ (this also holds for a flow shop that is never selected, whose load stays at most $\varepsilon$). The total load would then be at most $1+(k-1)(1+\varepsilon)<1+m(k-1)=P(J)$, since $1+\varepsilon<2\le m$, a contradiction. Consider the first moment at which $\ell_1$ is selected. Its load is then at least $1$ and minimal, so every other flow shop has load at least $1>\varepsilon$ at that moment, and hence has already been selected at least once. Therefore every flow shop receives a short job by the least-load rule, and by (ii) all final loads lie in $[L_{\min},L_{\min}+\varepsilon]$. Consequently $kL_{\min}+k\varepsilon\ge P(J)=1+m(k-1)$, and the makespan of $\ell_1$, which contains the long job, is at least
\[
L_{\min}+(m-1)\cdot1\ge\frac{1+m(k-1)}{k}-\varepsilon+(m-1)=m+(m-1)\Bigl(1-\frac1k\Bigr)-\varepsilon. \qedhere
\]
\end{proof}

\section{List scheduling with arbitrary ordering}\label{sec:arbitrary}

\subsection{Least load and least resulting makespan}

In $H_1$ the jobs are considered in an arbitrary order, and each job is assigned to a least loaded flow shop. Note that a least loaded flow shop does not necessarily have the least makespan. In $H_3$ each job $j$ is assigned to a flow shop minimizing the resulting makespan $P(J_\ell)+p_j+(m-1)\max\{\pmax(J_\ell),p_j\}$. Both rules lead to the same guarantee, with the same proof.

\begin{theorem}\label{thm:H1H3}
$H_1$ and $H_3$ are $\bigl(2-\frac1k\bigr)$-approximation algorithms, with running times $O(n\log k)$ and $O(nk)$, respectively. For every $m\ge1$, the bound is asymptotically tight for both algorithms.
\end{theorem}
\begin{proof}
By Lemma~\ref{lem:critical} and the remark following it, we may assume that the instance is critical, that the flow shop $\ell^*$ receiving the last job $n$ attains the makespan, and that $\ell^*$ holds at least one job besides $n$ (otherwise the makespan is $mp_n\le\OPT$). Let $J_\ell$ denote the set of jobs on flow shop $\ell$ just before job $n$ is assigned, so that $\sum_{\ell \in [k]}P(J_\ell)=P(J)-p_n$.

For $H_1$, the load of $\ell^*$ is minimal, hence at most the average load $\frac{P(J)-p_n}{k}$. After job $n$ is added, the maximal processing time of $\ell^*$ is at most $\pmax$, so
\[
\Cmax(\pi_{H_1})=P(J_{\ell^*})+p_n+(m-1)\pmax(J_{\ell^*}\cup\{n\})\le \frac{P(J)-p_n}{k}+p_n+(m-1)\pmax=\ub(p_n).
\]
For $H_3$, the resulting makespan of $\ell^*$ is minimal, hence at most the average resulting makespan:
\[
\Cmax(\pi_{H_3})\le\frac1k\sum_{\ell\in[k]}\Bigl[P(J_\ell)+p_n+(m-1)\max\{\pmax(J_\ell),p_n\}\Bigr]\le\frac{P(J)-p_n}{k}+p_n+(m-1)\pmax,
\]
which is also $\ub(p_n)$. In both cases, Lemma~\ref{lem:U}(a) with $p=p_n\le\pmax$ gives $\Cmax(\pi_H)\le\bigl(2-\frac1k\bigr)\OPT$.

\emph{Running time.} For $H_1$, we keep the flow shops in a priority queue keyed by their loads; each of the $n$ assignments takes $O(\log k)$ time. For $H_3$, the resulting makespan of every flow shop depends on $p_j$ through a maximum, so we evaluate all $k$ flow shops for each job, in $O(1)$ time each, by maintaining $P(J_\ell)$ and $\pmax(J_\ell)$; this takes $O(nk)$ time.

\emph{Tightness.} Consider $F_\varepsilon$ with the short jobs first in the list. For $H_1$ this is the situation of Lemma~\ref{lem:family}(iii). For $H_3$, the resulting makespan of assigning a short job to flow shop $\ell$ is $m\varepsilon$ if $\ell$ is empty and $P(J_\ell)+m\varepsilon$ otherwise, since all jobs already assigned have length $\varepsilon$; in both cases it equals the load plus $m\varepsilon$, so $H_3$ assigns the short jobs to least loaded flow shops. The resulting makespan of assigning the long job to flow shop $\ell$ is $P(J_\ell)+m$, so the long job is also assigned to a least loaded flow shop. Hence Lemma~\ref{lem:family}(iii) applies to $H_3$ as well, and together with Lemma~\ref{lem:family}(i) we obtain, for both algorithms,
\[
\frac{\Cmax(\pi_H(F_\varepsilon))}{\OPT(F_\varepsilon)}\ \ge\ \frac{m+m(1-\frac1k)-\varepsilon}{m+(m-1)\varepsilon}\ \xrightarrow[\varepsilon\to0]{}\ 2-\frac1k. \qedhere
\]
\end{proof}

For $m=1$, Theorem~\ref{thm:H1H3} is Graham's classical result~\cite{Graham1966}. Hence, replacing each machine by a proportionate flow shop does not change the approximation ratio of list scheduling with arbitrary ordering, provided that the jobs are assigned by load or by resulting makespan.

\subsection{Least current makespan}

In $H_4$ the jobs are considered in an arbitrary order, and each job is assigned to a flow shop with the least current makespan $C_\ell=P(J_\ell)+(m-1)\pmax(J_\ell)$. Unlike $H_3$, this rule ignores the increase of the bottleneck term caused by a job that becomes the longest job on its flow shop. As we show below, this makes $H_4$ worse than $H_1$ and $H_3$ when $m$ is large.

\begin{theorem}\label{thm:H4}
$H_4$ is a $\bigl(1+\bigl(2-\frac1m\bigr)\bigl(1-\frac1k\bigr)\bigr)$-approximation algorithm with running time $O(n\log k)$.
\end{theorem}
\begin{proof}
As in the proof of Theorem~\ref{thm:H1H3}, we may assume that the instance is critical, that $\ell^*$ receives job $n$ and attains the makespan, and that $\ell^*$ holds another job. Let $J_\ell$ be the set of jobs on flow shop $\ell$ just before job $n$ is assigned, and recall $\sum_{\ell \in [k]} P(J_\ell)=P(J)-p_n$. By the rule of $H_4$, $C_{\ell^*}\le C_\ell$ for every $\ell$. We distinguish between two cases.

\emph{Case 1: $p_n\le\pmax(J_{\ell^*})$.} The maximal processing time of $\ell^*$ does not change, so
\[
\Cmax(\pi_{H_4})=C_{\ell^*}+p_n\le\frac1k\sum_{\ell\in[k]}C_\ell+p_n\le\frac{P(J)-p_n}{k}+(m-1)\pmax+p_n=\ub(p_n),
\]
and Lemma~\ref{lem:U}(a) gives $\Cmax(\pi_{H_4})\le\bigl(2-\frac1k\bigr)\OPT\le\bigl(1+\bigl(2-\frac1m\bigr)\bigl(1-\frac1k\bigr)\bigr)\OPT$.

\emph{Case 2: $p_n>\pmax(J_{\ell^*})$.} Job $n$ becomes the longest job on $\ell^*$, and $\Cmax(\pi_{H_4})=P(J_{\ell^*})+mp_n$. For every $\ell\neq\ell^*$,
\[
P(J_{\ell^*})\le C_{\ell^*}\le C_\ell=P(J_\ell)+(m-1)\pmax(J_\ell)\le P(J_\ell)+(m-1)\pmax .
\]
Adding these $k-1$ inequalities to the identity $P(J_{\ell^*})=P(J_{\ell^*})$ gives $kP(J_{\ell^*})\le P(J)-p_n+(k-1)(m-1)\pmax$. Hence, using $p_n\le\pmax$,
\begin{align*}
\Cmax(\pi_{H_4})&\le\frac{P(J)-p_n}{k}+\Bigl(1-\frac1k\Bigr)(m-1)\pmax+mp_n\\
&=\frac{P(J)}{k}+\Bigl(1-\frac1k\Bigr)(m-1)\pmax+\Bigl(m-\frac1k\Bigr)p_n\\
&\le\frac{P(J)}{k}+\frac{(m-1)\pmax}{k}+\Bigl[(m-1)\Bigl(1-\frac2k\Bigr)+m-\frac1k\Bigr]\pmax\\
&\leq LB_1+(2m-1)\Bigl(1-\frac1k\Bigr)\pmax,
\end{align*}
Since $LB_1\le\OPT$ and $\pmax\le\OPT/m$, we obtain $\Cmax(\pi_{H_4})\le\OPT+\frac{2m-1}{m}\bigl(1-\frac1k\bigr)\OPT$, which is the claimed bound.

\emph{Running time.} Only the current makespan of the selected flow shop changes in each iteration. Hence, maintaining the flow shops in a priority queue keyed by their current makespans, each assignment takes $O(\log k)$ time.
\end{proof}

For $m=1$, $H_4$ coincides with $H_1$, and the bound of Theorem~\ref{thm:H4} reduces to $2-\frac1k$. For $m\ge2$, however, the bound is larger than $2-\frac1k$, and the following proposition shows that this is not an artifact of the analysis.

\begin{proposition}\label{prop:H4lb}
For every $k\ge2$, $m\ge1$ and $\delta>0$, there is an instance on which $H_4$ has approximation ratio at least $R(k,m)-\delta$, where
\[
R(k,m)=\frac{(k-1)(k+2m-1)+km}{k(k+m-1)}.
\]
In particular, $R(k,m)\to3-\frac2k$ as $m\to\infty$, which is also the limit of the bound of Theorem~\ref{thm:H4}; hence that bound is asymptotically tight as $m\to\infty$.
\end{proposition}
\begin{proof}
Let
\[
b=\frac{k}{(k-1)(k+2m-1)}\qquad\text{and}\qquad T=1+(k-1)(1-mb).
\]
We first note that $mb<1$: indeed, $mk<(k-1)(k+2m-1)$ is equivalent to $(k-2)(k+m)+1>0$, which holds for $k\ge2$. Hence $T>1>mb$. Let $\varepsilon>0$ be small, with $m\varepsilon<mb$ and $T/\varepsilon$ an integer. The list of instance $I$ consists of $k-1$ \emph{long} jobs of length $b$, followed by a block of $s$ \emph{short} jobs of length $\varepsilon$ (where $s\le T/\varepsilon$ is specified below), followed by one more long job $c$ of length $b$.

\emph{Behavior of $H_4$.} The first $k-1$ long jobs are assigned to distinct flow shops (Lemma~\ref{lem:emptyfirst}), each with current makespan $mb$; let $\ell$ be the flow shop that remains empty. Consider first the full block of $T/\varepsilon$ short jobs. A short job assigned to $\ell$ increases its current makespan by $m\varepsilon$ the first time and by $\varepsilon$ afterwards (its maximal processing time is $\varepsilon$); a short job assigned to any other flow shop increases its current makespan by exactly $\varepsilon$ (its maximal processing time remains $b>\varepsilon$). As long as the current makespan of $\ell$ is smaller than $mb$, flow shop $\ell$ is the unique minimizer and receives the short job. At the first moment when the current makespan of $\ell$ reaches at least $mb$, it is smaller than $mb+\varepsilon$, so all current makespans lie in an interval of length $\varepsilon$. Since every later assignment adds $\varepsilon$ to a flow shop of minimal current makespan, this property is maintained: from this moment on, all current makespans always lie in $[\lambda,\lambda+\varepsilon]$, where $\lambda$ is the current minimum.

Let $\sigma$ be the last short job of the full block that $H_4$ assigns to $\ell$, and let the block in $I$ consist of the short jobs preceding $\sigma$; that is, we truncate the block just before $\sigma$. We claim that at most $2(k-1)+1$ short jobs are removed. Indeed, let $c_\ell$ be the current makespan of $\ell$ after $\sigma$ is assigned. Just before $\sigma$ was assigned, $\ell$ was a minimizer with value $c_\ell-\varepsilon$, so every flow shop had current makespan at least $c_\ell-\varepsilon$ from then on. After $\sigma$, flow shop $\ell$ is never selected, so every selected flow shop had current makespan at most $c_\ell$ when selected. A flow shop selected twice after $\sigma$ would have value at least $c_\ell-\varepsilon+\varepsilon=c_\ell$ at its second selection and more than $c_\ell$ afterwards, so it is selected at most twice. This proves the claim.

In $I$, after the truncated block, the state of $H_4$ is exactly the state just before $\sigma$ was assigned. In that state $H_4$ selects $\ell$, and since the choice depends only on the current makespans and the tie-breaking rule, the long job $c$ is also assigned to $\ell$. Let $\lambda$ be the current makespan of $\ell$ at that moment. It is minimal and all current makespans lie in $[\lambda,\lambda+\varepsilon]$, while their sum equals the total length of the short jobs assigned plus $(k-1)mb+(m-1)\varepsilon$. The total length of the assigned short jobs is at least $T-(2k-1)\varepsilon$, hence
\[
\lambda\ \ge\ \frac{T-(2k-1)\varepsilon+(k-1)mb}{k}-\varepsilon\ =\ 1-O(\varepsilon),
\]
since $T+(k-1)mb=k$. The load of $\ell$ is $\lambda-(m-1)\varepsilon$, and after $c$ is added, its makespan is
\[
\Cmax(\pi_{H_4}(I))\ \ge\ \lambda-(m-1)\varepsilon+b+(m-1)b\ \ge\ 1+mb-O\bigl((k+m)\varepsilon\bigr).
\]

\emph{An alternative solution.} Assign all $k$ long jobs to one flow shop, with makespan $kb+(m-1)b=(k+m-1)b$, and spread the short jobs over the other $k-1$ flow shops so that the loads differ by at most $\varepsilon$; each of these flow shops has makespan at most $\frac{T}{k-1}+\varepsilon+(m-1)\varepsilon$. Since $\frac{T}{k-1}=\frac1{k-1}+1-mb$ and, by the choice of $b$, $(k+2m-1)b=\frac{k}{k-1}$, the two values coincide up to $m\varepsilon$:
\[
\frac{T}{k-1}=(k+m-1)b.
\]
Hence $\OPT(I)\le(k+m-1)b+m\varepsilon$, and
\begin{align*}
\frac{\Cmax(\pi_{H_4}(I))}{\OPT(I)}&\ge\frac{1+mb}{(k+m-1)b}-O\bigl((k+m)\varepsilon\bigr)
=\frac{(k-1)(k+2m-1)}{k(k+m-1)}+\frac{m}{k+m-1}-O\bigl((k+m)\varepsilon\bigr)\\
&=R(k,m)-O\bigl((k+m)\varepsilon\bigr).
\end{align*}
Choosing $\varepsilon$ small enough completes the proof. Finally, as $m\to\infty$, the numerator of $R(k,m)$ is $m(3k-2)+O(1)$ and the denominator is $km+O(1)$, so $R(k,m)\to3-\frac2k$; the bound of Theorem~\ref{thm:H4} tends to $1+2\bigl(1-\frac1k\bigr)=3-\frac2k$ as well.
\end{proof}

Since $3-\frac2k>2-\frac1k$ for $k\ge2$, $H_4$ is strictly worse than $H_1$ and $H_3$ in the worst case when $m$ is large. For example, for $k=3$ and $m=10$ we have $R(3,10)=\frac{74}{36}\approx2.06$, whereas $H_1$ and $H_3$ guarantee $\frac53$.

\section{List scheduling with LPT ordering}\label{sec:LPT}

In this section the jobs are ordered by the LPT rule, $p_1\ge p_2\ge\dots\ge p_n$ (ties broken by index), and we analyze the three rules \LL\ ($H_2$), \LR\ ($H_5$) and \LC\ ($H_6$).

\subsection{Structure: the rules \LR\ and \LC\ coincide under LPT}

\begin{lemma}\label{lem:H5H6}
$H_5$ and $H_6$ assign jobs $1,\dots,k$ to flow shops $1,\dots,k$, respectively, and assign every job $j>k$ to a flow shop with the least current makespan $C_\ell$ (ties broken by index). In particular, $H_5$ and $H_6$ produce the same solution.
\end{lemma}
\begin{proof}
By Lemma~\ref{lem:emptyfirst} and the tie-breaking rule, both algorithms assign job $j\le k$ to the empty flow shop of smallest index, which is flow shop $j$. Now let $j>k$. Every job assigned earlier is at least as long as $j$, so $\pmax(J_\ell)\ge p_j$ for every flow shop $\ell$ (all of which are nonempty), and the resulting makespan of $\ell$ is
\[
P(J_\ell)+p_j+(m-1)\max\{\pmax(J_\ell),p_j\}=C_\ell+p_j .
\]
Hence minimizing the resulting makespan is equivalent to minimizing the current makespan, with the same tie-breaking. By induction on $j$, the two algorithms make identical assignments.
\end{proof}

Lemma~\ref{lem:H5H6} explains why LPT ordering removes the weakness of the \LC\ rule identified in Theorem~\ref{thm:H4} and Proposition~\ref{prop:H4lb}. The bad instance of Proposition~\ref{prop:H4lb} relies on a long job arriving after short jobs and becoming the longest job on its flow shop, in which case the current makespan ignores the increase $(m-1)\bigl(p_j-\pmax(J_\ell)\bigr)$. Under LPT ordering, a job never becomes the strictly longest job on a nonempty flow shop, so the current makespan correctly predicts the resulting makespan, up to the common additive term $p_j$.

In the terminology of Section~\ref{sec:enum}, $H_5=H_6$ is the algorithm $H(1,\dots,k)$ applied to the restricted subproblem whose anchors are the $k$ longest jobs.

\subsection{Upper bounds}

\begin{lemma}\label{lem:H5bound}
Let $I$ be a critical instance for $H_5$ (equivalently, $H_6$) with $n>k$, in which the flow shop $\ell^*$ receiving job $n$ holds another job. Then
\begin{equation}\label{eq:H5bound}
\Cmax(\pi_{H_5})\le\frac{P(J)-p_n+(m-1)\sum_{i=1}^kp_i}{k}+p_n\ \le\ \ub(p_n).
\end{equation}
\end{lemma}
\begin{proof}
Since $\ell^*$ holds another job, $n>k$ by Lemma~\ref{lem:H5H6}. Just before job $n$ is assigned, flow shop $\ell$ holds job $\ell$ as its longest job, so the sum of the current makespans is $P(J)-p_n+(m-1)\sum_{i=1}^kp_i$. Job $n$ is assigned to a flow shop with the least current makespan, which is at most the average, and it does not change the maximal processing time of that flow shop. This gives the first inequality. The second follows from $\sum_{i=1}^kp_i\le k\pmax$.
\end{proof}

\begin{theorem}\label{thm:LPTupper}
\begin{enumerate}[label=(\alph*)]
\item For $m=1$, $H_2$, $H_5$ and $H_6$ coincide with Graham's LPT algorithm and are $\bigl(\frac43-\frac1{3k}\bigr)$-approximations.
\item For $m\ge2$, $H_2$, $H_5$ and $H_6$ are $\bigl(1+\bigl(1-\frac1m\bigr)\bigl(1-\frac1k\bigr)\bigr)$-approximation algorithms.
\item For $k=2$ and $m\ge2$, $H_5$ and $H_6$ are $\bigl(1+\frac{m-1}{2(m+1)}\bigr)$-approximation algorithms.
\end{enumerate}
The running time of each algorithm is $O(n\log n)$.
\end{theorem}
\begin{proof}
(a) For $m=1$ the three rules coincide (Section~\ref{sec:prelim}), and the claim is Graham's theorem~\cite{Graham1969}.

(b) Let $m\ge2$. By Lemma~\ref{lem:critical}, we may assume that the instance is critical, that the flow shop $\ell^*$ receiving job $n$ attains the makespan, and that $\ell^*$ holds another job (otherwise the makespan is $mp_n\le\OPT$). By Lemma~\ref{lem:emptyfirst}, $n>k$, and since the list is in LPT order, $p_n=\pmin$. For $H_2$, exactly as for $H_1$ in Theorem~\ref{thm:H1H3}, the load of $\ell^*$ before job $n$ is assigned is at most $\frac{P(J)-p_n}{k}$, so $\Cmax(\pi_{H_2})\le\ub(p_n)$. For $H_5$ and $H_6$, $\Cmax(\pi_{H_5})\le\ub(p_n)$ by Lemma~\ref{lem:H5bound}. In all three cases, Lemma~\ref{lem:U}(b) gives
\[
\Cmax(\pi_H)\le\OPT+\Bigl(1-\frac1k\Bigr)\bigl[(m-1)\pmax-(m-2)\pmin\bigr],
\]
and Lemma~\ref{lem:closing} with $q=k$, $B=\OPT$, $a=\pmax\le\OPT/m$ and $b=\pmin$ completes the proof.

(c) Let $k=2$ and $m\ge2$, and assume as in (b) that the instance is critical and $\ell^*$ holds another job, so $n\ge3$. Fix an optimal solution in which both flow shops are nonempty (Lemma~\ref{lem:nonempty}). By~\eqref{eq:H5bound} with $k=2$,
\begin{equation}\label{eq:k2}
\Cmax(\pi_{H_5})\le\frac{P(J)-p_n+(m-1)(p_1+p_2)}{2}+p_n .
\end{equation}
\emph{Case 1: jobs $1$ and $2$ are on different flow shops in the optimal solution.} Then~\eqref{eq:sumLB} gives $2\OPT\ge P(J)+(m-1)(p_1+p_2)$, and~\eqref{eq:k2} yields $\Cmax(\pi_{H_5})\le\OPT+\frac{p_n}{2}$. Since $n\ge3$, some flow shop holds two jobs in the optimal solution, so $\OPT\ge(m+1)p_n$. Hence, $\frac{\Cmax(\pi_{H_5})}{OPT}\leq \frac{OPT+\frac{p_n}{2}}{OPT}\leq1+\frac1{2(m+1)}\le1+\frac{m-1}{2(m+1)}$, where the last inequality uses $m\ge2$.

\emph{Case 2: jobs $1$ and $2$ share a flow shop in the optimal solution.} Then $\OPT\ge mp_1+p_2\ge(m+1)p_2$. The other flow shop is nonempty, so its maximal processing time is at least $p_n$, and~\eqref{eq:sumLB} gives $2\OPT\ge P(J)+(m-1)(p_1+p_n)$. By~\eqref{eq:k2},
\[
\Cmax(\pi_{H_5})-\OPT\le\frac{(m-1)(p_2-p_n)+p_n}{2}\le\frac{(m-1)p_2}{2}\le\frac{m-1}{2(m+1)}\OPT,
\]
where the middle inequality uses $p_n\le(m-1)p_n$, i.e., $m\ge2$.

\emph{Running time.} Sorting takes $O(n\log n)$ time. Afterwards, $H_2$ and $H_6$ require $O(\log k)$ time per job with a priority queue keyed by load and by current makespan, respectively. By Lemma~\ref{lem:H5H6}, $H_5$ can be implemented as $H_6$. Since $n>k$, the total running time is $O(n\log n)$.
\end{proof}

\subsection{Lower bounds}

For $2\le c\le k$ define
\[
G_c(k,m)=1-\frac{\lceil k/c\rceil}{k}+\frac{m}{m+c-1},\qquad G(k,m)=\max_{2\le c\le k}G_c(k,m).
\]

\begin{theorem}\label{thm:LPTlower}
\begin{enumerate}[label=(\alph*)]
\item For every $k\ge2$ and $m\ge2$, the bound of Theorem~\ref{thm:LPTupper}(b) is asymptotically tight for $H_2$.
\item For every $k\ge2$, $m\ge1$ and $\delta>0$, there is an instance on which $H_5$ and $H_6$ have approximation ratio at least $G(k,m)-\delta$.
\end{enumerate}
Consequently, since $G(2,m)=G_2(2,m)=1+\frac{m-1}{2(m+1)}$, the bound of Theorem~\ref{thm:LPTupper}(c) is asymptotically tight; and since $G(k,m)\ge G_k(k,m)=1-\frac1k+\frac{m}{m+k-1}\to2-\frac1k$ as $m\to\infty$, the bound of Theorem~\ref{thm:LPTupper}(b) for $H_5$ and $H_6$ is asymptotically tight as $m\to\infty$.
\end{theorem}
\begin{proof}
(a) Consider $F_\varepsilon$. Under LPT ordering, $H_2$ first places the long job on some flow shop $\ell_1$, and then assigns the short jobs, each to a least loaded flow shop. By Lemma~\ref{lem:family}(iv) and (i),
\[
\frac{\Cmax(\pi_{H_2}(F_\varepsilon))}{\OPT(F_\varepsilon)}\ge\frac{m+(m-1)(1-\frac1k)-\varepsilon}{m+(m-1)\varepsilon}\xrightarrow[\varepsilon\to0]{}1+\Bigl(1-\frac1m\Bigr)\Bigl(1-\frac1k\Bigr).
\]

(b) Fix $2\le c\le k$ and let $g=\lceil k/c\rceil$; note that $g<k$. Let $T=(k-g)(m+c-1)$, and let $\varepsilon>0$ be such that $T/((k-g)\varepsilon)$ is an integer. The instance consists of $k$ jobs of length $1$ and $T/\varepsilon$ jobs of length $\varepsilon$. By Lemma~\ref{lem:H5H6}, $H_5$ places one long job on each flow shop. Hence every flow shop has maximal processing time $1$, and the final makespans sum to $P(J)+k(m-1)=km+T$. Therefore $\Cmax(\pi_{H_5})\ge m+T/k$. On the other hand, distribute the $k$ long jobs over $g$ flow shops with at most $c$ long jobs each, giving makespan at most $c+(m-1)$, and spread the short jobs evenly over the other $k-g$ flow shops, giving makespan $\frac{T}{k-g}+(m-1)\varepsilon=m+c-1+(m-1)\varepsilon$. Hence
\[
\frac{\Cmax(\pi_{H_5})}{\OPT}\ge\frac{m+\frac{k-g}{k}(m+c-1)}{m+c-1+(m-1)\varepsilon}\xrightarrow[\varepsilon\to0]{}\frac{m}{m+c-1}+1-\frac gk=G_c(k,m).
\]
Choosing the maximizing $c$ and $\varepsilon$ small enough completes the proof. The identity $G_2(2,m)=\frac12+\frac{m}{m+1}=1+\frac{m-1}{2(m+1)}$ is straightforward, and for $k=2$ the maximum defining $G$ has only the term $c=2$.
\end{proof}

\paragraph{Discussion.}
For $m\ge2$, the three rules have the same upper bound $1+\bigl(1-\frac1m\bigr)\bigl(1-\frac1k\bigr)$ under LPT ordering, which is strictly smaller than the bound $2-\frac1k$ of $H_1$ and $H_3$ for every $m$. Hence LPT ordering helps in the same way as for $P\,||\,\Cmax$, but the gain vanishes as $m\to\infty$: the bound tends to $2-\frac1k$, and it is tight for $H_2$ for every $m$ and for $H_5=H_6$ as $m\to\infty$. For $k=2$, however, $H_5=H_6$ is strictly better than $H_2$: its tight ratio is $1+\frac{m-1}{2(m+1)}$, whereas $H_2$ has tight ratio $1+\frac{m-1}{2m}$. For $k\ge3$ a gap remains between $G(k,m)$ and the upper bound; for example, for $k=4$ and $m=2$ we have $G(4,2)=G_2(4,2)=\frac76$, while the upper bound equals $\frac{11}8$.

The family in Theorem~\ref{thm:LPTlower}(b) shows why $H_5$ loses for large $m$. By Lemma~\ref{lem:H5H6}, $H_5$ commits to the $k$ longest jobs as the leading jobs of the $k$ flow shops, whereas the optimal solution groups up to $c$ of them on one flow shop, where they share the bottleneck term $(m-1)\pmax$. This is exactly what the enumeration of leading jobs in Section~\ref{sec:enum} repairs. In contrast, the family $F_\varepsilon$ shows why $H_2$ loses: balancing loads ignores the bottleneck term, so short jobs are placed on the flow shop of the long job, whose makespan is already large.

\subsection{Optimality when every flow shop holds at most two jobs}

The following result complements Theorem~\ref{thm:LPTupper}: if the optimal makespan is small relative to the shortest job, then every flow shop holds at most two jobs in every optimal solution, and $H_2$ is optimal. (The corresponding result for $H_5=H_6$ is Corollary~\ref{cor:H5opt} in Section~\ref{sec:enum}.)

\begin{proposition}\label{prop:H2opt}
Let $m\ge2$. If $\OPT<(m+2)\pmin$, then $H_2$ produces an optimal solution.
\end{proposition}
\begin{proof}
A shop with at least three jobs has makespan at least $3p_n+(m-1)p_n=(m+2)p_n$; hence
each shop in the optimal solution has at most two jobs and $n\le2k$. Adding $2k-n$
dummy jobs of length $0$ at the end of the list changes neither the solution produced
by the algorithm nor $\OPT$, so we may assume that $n=2k$ and that each shop in the
optimal solution has exactly two jobs. Moreover, since $\OPT\ge m\pmax=mp_1$ and
$m\ge2$, we have $p_1<\big(1+\frac{2}{m}\big)p_n\le2p_n$ (for the original, non-dummy
jobs). Consequently, while a shop with a single job exists, its load is at most
$p_1<2p_n$, which is smaller than the load of any shop with two jobs. Therefore, the
algorithm assigns jobs $1,\dots,k$ to distinct shops and job $k+t$ to the shop of job
$k+1-t$ for $t\in[k]$ (up to relabeling of jobs with equal processing times), and its
makespan is
\[
\Cmax=\max_{i\in[k]}\{mp_i+p_{2k+1-i}\}.
\]
Let $i$ attain the maximum, let $j=2k+1-i$, $A=\{1,\dots,i\}$ and $B=\{1,\dots,j\}$.
In the optimal solution, some shop contains a job $a\in A$ together with another job
$b\in B$; otherwise each of the $i$ jobs of $A$ is in a different shop, paired with a
job of index larger than $j$, and the remaining $j-i=2k+1-2i$ jobs of $B\setminus A$
must fit into the $2(k-i)$ positions of the other $k-i$ shops, which is impossible.
The makespan of this shop is at least $m\max\{p_a,p_b\}+\min\{p_a,p_b\}\ge mp_i+p_j$,
since $a\le i$ and $a,b\le j$. Hence $\OPT\ge\Cmax$.
\end{proof}

\begin{remark}
Proposition~\ref{prop:H2opt} does not hold without the assumption $\OPT<(m+2)\pmin$, even if $n\le2k$. Consider $k=2$, $m=10$ and $p=(10,9,2,2)$. Algorithm $H_2$ produces $\{\{10,2\},\{9,2\}\}$ with makespan $12+9\cdot10=102$, whereas $\{\{10\},\{9,2,2\}\}$ has makespan $\max\{100,13+9\cdot9\}=100$; here $(m+2)\pmin=24$.
\end{remark}

\section{Enumerating the leading jobs}\label{sec:enum}

\subsection{Restricted subproblems}

Throughout this section, the jobs are indexed in LPT order, $p_1\ge\dots\ge p_n$, with ties broken by index. For a set of jobs, its \emph{leading job} is the job with the largest processing time in the set, with ties broken in favor of the smallest index. By Lemma~\ref{lem:nonempty}, we may assume that every flow shop is nonempty in an optimal solution.

We partition the problem into subproblems according to the leading jobs. For $1=j_1<j_2<\dots<j_k\le n$, the \emph{$(j_1,\dots,j_k)$-subproblem} is the restricted version of the problem in which, for every $\ell\in[k]$, job $j_\ell$ is assigned to flow shop $\ell$, and every job $j$ assigned to flow shop $\ell$ satisfies $p_j\le p_{j_\ell}$. We call $j_1,\dots,j_k$ the \emph{anchors} of the subproblem. Let
\[
\Omega=\bigl\{(j_1,\dots,j_k): j_1=1<j_2<\dots<j_k\le n\bigr\},\qquad |\Omega|=\binom{n-1}{k-1}=O(n^{k-1}),
\]
and let $\OPT(j_1,\dots,j_k)$ denote the optimal value of the $(j_1,\dots,j_k)$-subproblem.

\begin{lemma}\label{lem:subproblems}
\begin{enumerate}[label=(\roman*)]
\item $\OPT=\min_{(j_1,\dots,j_k)\in\Omega}\OPT(j_1,\dots,j_k)$.
\item If an algorithm returns, for each $(j_1,\dots,j_k)\in\Omega$, a feasible solution of value $z(j_1,\dots,j_k)\le\rho\,\OPT(j_1,\dots,j_k)$, then the best of these solutions is a $\rho$-approximation for the original problem.
\item In every feasible solution of the $(j_1,\dots,j_k)$-subproblem, the maximal processing time of flow shop $\ell$ is $p_{j_\ell}$. Consequently, every feasible solution has average makespan
\[
\frac1k\sum_{\ell\in[k]}\Cmax(J_\ell)=\frac{P(J)+(m-1)\sum_{\ell\in[k]}p_{j_\ell}}{k},
\]
and $\OPT(j_1,\dots,j_k)\ge\frac{P(J)+(m-1)\sum_{\ell \in [k]}p_{j_\ell}}{k}$ and $\OPT(j_1,\dots,j_k)\ge mp_1$.
\end{enumerate}
\end{lemma}
\begin{proof}
(i) Every feasible solution of a subproblem is feasible for the original problem, so the right-hand side is at least $\OPT$. Conversely, take an optimal solution in which every flow shop is nonempty, and renumber its flow shops in increasing order of the indices of their leading jobs. This solution is feasible for the subproblem whose anchors are these leading jobs, the first of which is job $1$. (ii) Let $z_H$ be the best value. By (i),
\[
z_H=\min_{\Omega}z(j_1,\dots,j_k)\le\min_{\Omega}\rho\,\OPT(j_1,\dots,j_k)=\rho\,\OPT .
\]
(iii) Flow shop $\ell$ holds $j_\ell$ and only jobs that are not longer, so its maximal processing time is $p_{j_\ell}$; the formula for the average follows from~\eqref{eq:pfs}. The maximum is at least the average, and flow shop $1$ has makespan at least $mp_1$.
\end{proof}

Note that the lower bound in Lemma~\ref{lem:subproblems}(iii) is never weaker than $LB_1$ of Lemma~\ref{lem:LB}, since $\sum_\ell p_{j_\ell}\ge p_1+(k-1)\pmin$. Moreover, since the average makespan is the same for every feasible solution of the subproblem, the flow shop with the least makespan in any feasible solution has makespan at most this lower bound.

\subsection{Anchored list scheduling}

Given a $(j_1,\dots,j_k)$-subproblem, we say that job $j$ is \emph{eligible} on flow shop $\ell$ if $p_j\le p_{j_\ell}$. Every job is eligible on flow shop $1$, since $p_{j_1}=p_1$. We consider two anchored list scheduling algorithms. Both first assign each anchor $j_\ell$ to flow shop $\ell$, and then consider the remaining $r=n-k$ \emph{non-anchor} jobs $y_1,\dots,y_r$ in LPT order ($p_{y_1}\ge\dots\ge p_{y_r}$). Each non-anchor job is assigned to an eligible flow shop
\begin{itemize}
\item with the least current makespan $P(J_\ell)+(m-1)p_{j_\ell}$, in algorithm $H(j_1,\dots,j_k)$ (makespan balancing); or
\item with the least load $P(J_\ell)$, in algorithm $H'(j_1,\dots,j_k)$ (load balancing).
\end{itemize}
Ties are broken by index. Both algorithms produce feasible solutions of the subproblem, whose values we denote by $z(j_1,\dots,j_k)$ and $z'(j_1,\dots,j_k)$, respectively. For $m=1$ the two rules coincide. Note that, since the maximal processing time of flow shop $\ell$ is $p_{j_\ell}$ throughout, the current makespan correctly predicts the resulting makespan up to the common additive term $p_{y}$, exactly as in Lemma~\ref{lem:H5H6}. Indeed, $H(1,\dots,k)$ is precisely $H_5=H_6$: by Lemma~\ref{lem:H5H6}, these algorithms place jobs $1,\dots,k$ on distinct flow shops, every later job is eligible everywhere (since $p_j\le p_k$ for $j>k$), and later jobs are assigned in LPT order to a flow shop with the least current makespan.

Both algorithms are of the form required by Lemma~\ref{lem:critical}, with the anchors as pre-placed jobs. Deleting non-anchor jobs from a feasible solution of a subproblem keeps it feasible, so Lemma~\ref{lem:critical} applies with $\OPT$ replaced by $\OPT(j_1,\dots,j_k)$.

The next lemma is the key structural result of this section. It is the anchored analogue of Proposition~\ref{prop:H2opt}.

\begin{lemma}\label{lem:twojobs}
Consider a $(j_1,\dots,j_k)$-subproblem, and let $p^{\circ}$ be the shortest processing time of a non-anchor job. If $\OPT(j_1,\dots,j_k)<(m+2)p^{\circ}$, then $H(j_1,\dots,j_k)$ produces an optimal solution of the subproblem.
\end{lemma}
\begin{proof}
A flow shop with its anchor $j_\ell$ and two non-anchor jobs $y,y'$ has makespan at least $mp_{j_\ell}+p_y+p_{y'}\ge(m+2)p^{\circ}$, since $p_{j_\ell}\ge p_y\ge p^\circ$ and $p_{y'}\ge p^\circ$. Hence, in every optimal solution of the subproblem, each flow shop holds at most one non-anchor job.

Let $\ell^*$ be a flow shop attaining $z(j_1,\dots,j_k)$. If $\ell^*$ holds no non-anchor job, then $z(j_1,\dots,j_k)=mp_{j_{\ell^*}}\le mp_1\le\OPT(j_1,\dots,j_k)$, and the solution is optimal. Otherwise, let $y_t$ be the last non-anchor job assigned to $\ell^*$, let $C^*$ be the current makespan of $\ell^*$ just before $y_t$ is assigned, and let
\[
E_t=\{\ell\in[k]: p_{j_\ell}\ge p_{y_t}\}
\]
be the set of flow shops on which $y_t$ is eligible. Then $z(j_1,\dots,j_k)=C^*+p_{y_t}$, and $C^*$ is not larger than the current makespan of any flow shop in $E_t$ at that moment. Since $p_{y_i}\ge p_{y_t}$ for $i\le t$, the jobs $y_1,\dots,y_t$ are eligible only on flow shops in $E_t$, both in the algorithm and in every feasible solution.

Let $D\subseteq E_t$ be the set of flow shops that hold at least one non-anchor job just before $y_t$ is assigned. These non-anchor jobs are among $y_1,\dots,y_{t-1}$, so $|D|\le t-1$. In an optimal solution, the jobs $y_1,\dots,y_t$ are assigned to $t$ distinct flow shops in $E_t$, since each flow shop holds at most one non-anchor job. Hence one of them, say $y_i$, is assigned to a flow shop $\ell'\in E_t\setminus D$. Just before $y_t$ is assigned by the algorithm, flow shop $\ell'$ holds only its anchor, so its current makespan is $mp_{j_{\ell'}}\ge C^*$. Therefore
\[
\OPT(j_1,\dots,j_k)\ge mp_{j_{\ell'}}+p_{y_i}\ge C^*+p_{y_t}=z(j_1,\dots,j_k),
\]
and the solution produced by $H(j_1,\dots,j_k)$ is optimal.
\end{proof}

\begin{corollary}\label{cor:H5opt}
If $\OPT<(m+2)\pmin$, then $H_5$ and $H_6$ produce optimal solutions.
\end{corollary}
\begin{proof}
As in the proof of Proposition~\ref{prop:H2opt}, every flow shop holds at most two jobs in every optimal solution. Let $A=\{1,\dots,k\}$. We claim that there is an optimal solution in which the jobs of $A$ are on distinct flow shops. Suppose that some flow shop holds two jobs $a,b\in A$ with $a<b$; it holds no other job. Then some flow shop $\ell'$ holds no job of $A$, and every job on $\ell'$ has index larger than $k$, hence processing time at most $p_b$. If $\ell'$ is empty, move $b$ to $\ell'$: the two flow shops have makespans $mp_a$ and $mp_b$, both at most $mp_a+p_b$. Otherwise, let $c$ be a longest job on $\ell'$ and swap $b$ and $c$. The first flow shop then has makespan $mp_a+p_c\le mp_a+p_b$. The flow shop $\ell'$ holds $b$ and possibly one more job $d$ with $p_d\le p_c\le p_b$, so its makespan is at most $mp_b+p_d\le mp_a+p_b$. Thus the makespan does not increase, every flow shop still holds at most two jobs, and the number of flow shops holding a job of $A$ grows by one. Repeating the argument proves the claim.

In such an optimal solution, job $\ell\in A$ is the leading job of its flow shop, so after renumbering the flow shops the solution is feasible for the $(1,\dots,k)$-subproblem. Hence $\OPT(1,\dots,k)=\OPT<(m+2)\pmin$, where $\pmin=p_n$ is also the shortest processing time of a non-anchor job. By Lemma~\ref{lem:twojobs}, $H(1,\dots,k)$ is optimal for this subproblem, and hence for the original problem. Since $H(1,\dots,k)=H_5=H_6$, the claim follows.
\end{proof}

\subsection{Enumeration with makespan balancing}

\begin{theorem}\label{thm:enumC}
Applying $H(j_1,\dots,j_k)$ to each of the $\binom{n-1}{k-1}$ subproblems and returning the best solution is a $\bigl(1+\frac1{m+2}\bigl(1-\frac1k\bigr)\bigr)$-approximation algorithm with running time $O(n\log n+kn^k)$.
\end{theorem}
\begin{proof}
By Lemma~\ref{lem:subproblems}(ii), it suffices to show that $z(j_1,\dots,j_k)\le\bigl(1+\frac1{m+2}\bigl(1-\frac1k\bigr)\bigr)\OPT(j_1,\dots,j_k)$ for every $(j_1,\dots,j_k)\in\Omega$. Fix a subproblem and write $\OPT_\Omega=\OPT(j_1,\dots,j_k)$. By Lemma~\ref{lem:critical}, we may assume that the last non-anchor job $y_r$ is assigned to a flow shop $\ell^*$ that attains $z(j_1,\dots,j_k)$. (If the flow shop attaining the makespan holds no non-anchor job, then $z(j_1,\dots,j_k)=mp_{j_\ell}\le mp_1\le\OPT_\Omega$.) Let
\[
E=\{\ell\in[k]: p_{j_\ell}\ge p_{y_r}\}
\]
be the set of flow shops on which $y_r$ is eligible; note that $\ell^*\in E$ and $1\in E$. Let $X$ consist of the anchors of the flow shops in $E$ and the non-anchor jobs $y_1,\dots,y_{r-1}$. Every non-anchor job $y_i$ with $i<r$ satisfies $p_{y_i}\ge p_{y_r}>p_{j_\ell}$ for every $\ell\notin E$, and is therefore assigned to a flow shop in $E$. Hence, just before $y_r$ is assigned, the flow shops in $E$ contain exactly the jobs of $X$, and the sum of their current makespans is $P(X)+(m-1)\sum_{\ell\in E}p_{j_\ell}$. Since $y_r$ is assigned to an eligible flow shop with the least current makespan, and no further job is assigned to $\ell^*$,
\begin{equation}\label{eq:zE}
z(j_1,\dots,j_k)\le\frac{P(X)+(m-1)\sum_{\ell\in E}p_{j_\ell}}{|E|}+p_{y_r}.
\end{equation}

Consider the instance $I_E$ with flow shops $E$, the anchors of $E$, and the non-anchor jobs $y_1,\dots,y_r$, viewed as a subproblem with these anchors, and let $\OPT_E$ be its optimal value. By the argument above, in every feasible solution of the original subproblem all the non-anchor jobs $y_1,\dots,y_r$ are assigned to flow shops in $E$. Hence restricting an optimal solution of the subproblem to $I_E$ yields $\OPT_E\le\OPT_\Omega$. By Lemma~\ref{lem:subproblems}(iii) applied to $I_E$,
\begin{equation}\label{eq:OPTE}
\OPT_E\ge\frac{P(X)+p_{y_r}+(m-1)\sum_{\ell\in E}p_{j_\ell}}{|E|}.
\end{equation}
Job $y_r$ is the shortest non-anchor job of $I_E$. We distinguish between two cases.

\emph{Case 1: $\OPT_E<(m+2)p_{y_r}$.} Applied to $I_E$, the algorithm considers the same jobs in the same order, and each of them is eligible only on flow shops in $E$; hence it makes exactly the same assignments as $H(j_1,\dots,j_k)$ on the flow shops in $E$. By Lemma~\ref{lem:twojobs}, it is optimal for $I_E$, so $z(j_1,\dots,j_k)=\Cmax(J_{\ell^*})\le\OPT_E\le\OPT_\Omega$.

\emph{Case 2: $\OPT_E\ge(m+2)p_{y_r}$.} Combining~\eqref{eq:zE} and~\eqref{eq:OPTE} with $|E|\le k$, we obtain
\[
z(j_1,\dots,j_k)\le\OPT_E+\Bigl(1-\frac1{|E|}\Bigr)p_{y_r}\le\OPT_E+\frac{\OPT_E}{m+2}\Bigl(1-\frac1k\Bigr)\le\Bigl(1+\frac1{m+2}\Bigl(1-\frac1k\Bigr)\Bigr)\OPT_\Omega .
\]

\emph{Running time.} We sort the jobs in LPT order once, in $O(n\log n)$ time. For each subproblem, each of the at most $n-k$ iterations finds an eligible flow shop with the least current makespan in $O(k)$ time. Since there are $\binom{n-1}{k-1}=O(n^{k-1})$ subproblems, the total running time is $O(n\log n+kn^k)$.
\end{proof}

The bound of Theorem~\ref{thm:enumC} is strictly smaller than the bound $1+\bigl(1-\frac1m\bigr)\bigl(1-\frac1k\bigr)$ of Theorem~\ref{thm:LPTupper} for every $m\ge2$, since $\frac1{m+2}<1-\frac1m$ is equivalent to $m^2>2$; the two bounds coincide for $m=1$, where both equal Graham's $\frac43-\frac1{3k}$. In contrast to Theorem~\ref{thm:LPTupper}, increasing $m$ improves the approximation ratio, which tends to $1$ as $m\to\infty$. Since $H_5=H(1,\dots,k)$ is one of the runs, the algorithm of Theorem~\ref{thm:enumC} never returns a worse solution than $H_5$ and $H_6$.

\begin{proposition}\label{prop:enumlb}
For every $k\ge2$ and $m\ge1$, there is an instance on which the algorithm of Theorem~\ref{thm:enumC} has approximation ratio at least $\frac{3m+5}{3m+4}=1+\frac1{3m+4}$.
\end{proposition}
\begin{proof}
The instance consists of $k-2$ \emph{big} jobs of length $\beta=3+\frac4m$, one job of length $\alpha=3+\frac1m$, two jobs of length $3$ and two jobs of length $2$. Note that $\beta>\alpha>3>2$, $m\beta=3m+4$ and $m\alpha=3m+1$. Placing each big job alone, the job of length $\alpha$ with one job of length $3$, and the remaining three jobs together yields makespan $\max\{3m+4,\ m\alpha+3,\ 3+2+2+3(m-1)\}=3m+4\ge\OPT$.

We show that $z(j_1,\dots,j_k)\ge3m+5$ for every $(j_1,\dots,j_k)\in\Omega$. A flow shop that holds a big job and another job has makespan at least $m\beta+2=3m+6$, so assume that in the solution of $H(j_1,\dots,j_k)$ every big job is alone. The remaining two anchors are among the five other jobs, and the job of length $\alpha$ is one of them; otherwise it would be placed on a flow shop whose anchor is at least as long, that is, with a big job. If the other anchor has length $2$, then both jobs of length $3$ are eligible only on the flow shop of $\alpha$ and on flow shops of big jobs. Since the latter stay alone, $z(j_1,\dots,j_k)\ge m\alpha+6=3m+7$. If the other anchor has length $3$, the current makespans are $3m+1$ (anchor $\alpha$), $3m$ (anchor $3$) and $3m+4$ (big jobs). The non-anchor jobs, in LPT order, are then placed as follows:
\begin{itemize}
\item the job of length $3$ goes to the flow shop with current makespan $3m$, which reaches $3m+3$;
\item the first job of length $2$ goes to the flow shop of $\alpha$, which reaches $3m+3$;
\item the second job of length $2$ goes to one of the two flow shops at $3m+3$, which reaches $3m+5$.
\end{itemize}
Hence $\min_\Omega z(j_1,\dots,j_k)\ge3m+5$, and the ratio is at least $\frac{3m+5}{3m+4}$.
\end{proof}

Proposition~\ref{prop:enumlb} leaves a gap to Theorem~\ref{thm:enumC} already for $m=1$: for $k=2$ it gives $\frac87$, whereas the upper bound is $\frac76$.

\subsection{Enumeration with load balancing}

\begin{theorem}\label{thm:enumL}
Applying $H'(j_1,\dots,j_k)$ to each of the $\binom{n-1}{k-1}$ subproblems and returning the best solution is a $\bigl(1+\bigl(1-\frac1m\bigr)\bigl(1-\frac1k\bigr)\bigr)$-approximation for $m\ge2$, and a $\bigl(\frac43-\frac1{3k}\bigr)$-approximation for $m=1$, with running time $O(n\log n+kn^k)$. For every $m\ge2$, the bound is asymptotically tight.
\end{theorem}
\begin{proof}
For $m=1$ the claim follows from Theorem~\ref{thm:enumC}, since both algorithms coincide. Let $m\ge2$. By Lemma~\ref{lem:subproblems}(ii), it suffices to bound $z'(j_1,\dots,j_k)$ for every subproblem. Define $\ell^*$, $E$, $X$, $I_E$ and $\OPT_E$ as in the proof of Theorem~\ref{thm:enumC} (again using Lemma~\ref{lem:critical}). As shown there, just before $y_r$ is assigned the flow shops in $E$ contain exactly the jobs of $X$, and~\eqref{eq:OPTE} holds with $\OPT_E\le\OPT_\Omega$. Since $y_r$ is assigned to an eligible flow shop with the least load, the load of $\ell^*$ just before $y_r$ is assigned is at most $P(X)/|E|$, and since no further job is assigned to $\ell^*$,
\[
z'(j_1,\dots,j_k)\le\frac{P(X)}{|E|}+p_{y_r}+(m-1)p_{j_{\ell^*}} .
\]
Every anchor of a flow shop in $E$ has processing time at least $p_{y_r}$, so $\sum_{\ell\in E}p_{j_\ell}\ge p_{j_{\ell^*}}+(|E|-1)p_{y_r}$. Substituting this into~\eqref{eq:OPTE} and subtracting,
\begin{align*}
z'(j_1,\dots,j_k)-\OPT_E&\le\Bigl(1-\frac1{|E|}\Bigr)p_{y_r}+(m-1)\Bigl(p_{j_{\ell^*}}-\frac{p_{j_{\ell^*}}+(|E|-1)p_{y_r}}{|E|}\Bigr)\\
&=\Bigl(1-\frac1{|E|}\Bigr)\bigl[(m-1)p_{j_{\ell^*}}-(m-2)p_{y_r}\bigr].
\end{align*}
Lemma~\ref{lem:closing} with $Z=z'(j_1,\dots,j_k)$, $B=\OPT_E\le\OPT_\Omega$, $q=|E|\le k$, $a=p_{j_{\ell^*}}\le p_1\le\OPT_\Omega/m$ and $b=p_{y_r}$ completes the approximation proof, with $\OPT_\Omega$ in the role of $\OPT$. The running time is established as in Theorem~\ref{thm:enumC}.

\emph{Tightness.} Consider $F_\varepsilon$. In every subproblem, the anchors are the long job and $k-1$ short jobs, so all subproblems are identical up to relabeling of the short jobs. In each of them, $H'$ starts with the long job on flow shop $1$ and one short job on each other flow shop, and then assigns the remaining short jobs, each eligible everywhere, to a least loaded flow shop. This is exactly the situation of Lemma~\ref{lem:family}(iv), so every run has makespan at least $m+(m-1)\bigl(1-\frac1k\bigr)-\varepsilon$, while $\OPT(F_\varepsilon)\le m+(m-1)\varepsilon$ by Lemma~\ref{lem:family}(i). As $\varepsilon\to0$, the ratio tends to $1+\bigl(1-\frac1m\bigr)\bigl(1-\frac1k\bigr)$.
\end{proof}

For $m\ge2$ the bound of Theorem~\ref{thm:enumL} coincides with that of Theorem~\ref{thm:LPTupper}, and both are attained asymptotically by the same family $F_\varepsilon$. In fact, on $F_\varepsilon$ every run of $H'$ coincides with $H_2$. Hence, in the worst case, enumerating anchors does not improve load balancing with LPT ordering. It does improve makespan balancing: the ratio of $H_5$, which is a single run of $H(j_1,\dots,j_k)$, tends to $2-\frac1k$ as $m\to\infty$, whereas Theorem~\ref{thm:enumC} gives a ratio that tends to $1$. The reason is the same as for $H_2$: balancing loads ignores the term $(m-1)p_{j_\ell}$, so short jobs are placed on the flow shop of the long anchor, whose makespan is already large.

\section{A MULTIFIT-type algorithm}\label{sec:multifit}

The enumeration algorithm of Theorem~\ref{thm:enumC} achieves a ratio that tends to $1$ as $m\to\infty$, but its running time $O(kn^k)$ is polynomial only for fixed $k$. The list scheduling algorithms run in $O(n\log n)$ time, but their ratios tend to $2-\frac1k$. In this section we show that a dual-approximation approach in the spirit of Hochbaum and Shmoys~\cite{HochbaumShmoys1987} and of the MULTIFIT algorithm of Coffman, Garey and Johnson~\cite{CoffmanGareyJohnson1978} combines the advantages of both: its running time is polynomial in $n$, $k$ and $\log(mP(J))$, and its ratio tends to $1$ as $m\to\infty$.

The idea is to guess a target value $T$ for the makespan and to fill the flow shops one after the other with the longest jobs, as long as the makespan of the current flow shop does not exceed $T$. A natural first attempt is to take $T$ equal to a lower bound on $\OPT$, such as $\max\{LB_1,LB_2,LB_3\}$, and to assign the jobs that remain at the end by list scheduling. This repairs all the bad families of the previous sections, on which the lower bound is (nearly) tight, but it fails when the lower bound is weak: on such instances it separates long jobs that should share a flow shop, and it behaves like $H_5$. For example, for $k=2$, $m=4$ and $p=(28,27,19,19,19,15,10)$ we have $\max\{LB_1,LB_2,LB_3\}=127$ and $\OPT=139$ (attained by $\{28,27\}$ and $\{19,19,19,15,10\}$), whereas this rule and $H_5$ both return makespan $156$. We therefore search for the target value.

\subsection{The algorithm}

As before, the jobs are indexed in LPT order, $p_1\ge\dots\ge p_n$, and all processing times are integers.

\begin{definition}
For a target $T$, procedure $\mathrm{FF}(T)$ considers the jobs in LPT order and assigns each job $j$ to the flow shop $\ell$ of smallest index such that $\Cmax(J_\ell\cup\{j\})\le T$, where $J_\ell$ is the set of jobs already assigned to $\ell$. If no such flow shop exists, $\mathrm{FF}(T)$ \emph{fails} at job $j$; otherwise it \emph{succeeds} and returns a solution of makespan at most $T$.
\end{definition}

\begin{lemma}\label{lem:FFbasic}
\begin{enumerate}[label=(\roman*)]
\item The flow shops are opened in the order $1,2,\dots,k$: when $\mathrm{FF}(T)$ considers a job, the nonempty flow shops form a prefix $\{1,\dots,s\}$. The first job assigned to a flow shop is its leading job, and if $j$ is assigned to a nonempty flow shop $\ell$, then $\Cmax(J_\ell\cup\{j\})=\Cmax(J_\ell)+p_j$.
\item If $T\ge\OPT$ and $\mathrm{FF}(T)$ fails at job $j$, then all $k$ flow shops are nonempty at that moment; in particular, $j\ge k+1$.
\item If $\mathrm{FF}(T)$ fails at job $j$, then $\mathrm{FF}(T)$ applied to the instance $I_j$ consisting of jobs $1,\dots,j$ fails at its last job $j$, and $\OPT(I_j)\le\OPT$.
\item $\mathrm{FF}(T)$ and $\mathrm{FF}(\lfloor T\rfloor)$ make exactly the same decisions.
\item If $T<\OPT$, then $\mathrm{FF}(T)$ fails.
\end{enumerate}
\end{lemma}
\begin{proof}
(i) A job is assigned to an empty flow shop only if it does not fit into any nonempty one, and among the empty flow shops the one of smallest index is chosen; this proves the first claim. Since the jobs are considered in LPT order, every job assigned to a flow shop after its first job is not longer than the first job, which proves the second and third claims. (ii) An empty flow shop accepts job $j$, since $\Cmax(\{j\})=mp_j\le mp_1\le\OPT\le T$. Hence, if $\mathrm{FF}(T)$ fails at $j$, no flow shop is empty; since each flow shop holds at least one of the jobs $1,\dots,j-1$, we have $j-1\ge k$. (iii) The decisions for jobs $1,\dots,j$ depend only on these jobs, and deleting jobs from an optimal solution does not increase its makespan. (iv) All the compared quantities $\Cmax(J_\ell\cup\{j\})$ are integers, and an integer is at most $T$ if and only if it is at most $\lfloor T\rfloor$. (v) If $\mathrm{FF}(T)$ succeeds, it returns a solution of makespan at most $T$, so $T\ge\OPT$.
\end{proof}

Note that, as for MULTIFIT, success of $\mathrm{FF}(T)$ is not necessarily monotone in $T$. This is why the guarantee below is stated for \emph{every} $T$ above a threshold, and why the search is organized as follows.

\paragraph{Algorithm MF.} Compute any feasible solution, for example by $H_2$, and let $U$ be its makespan. Let $\mathrm{lo}=\lceil\max\{LB_1,LB_2\}\rceil-1$ (an integer smaller than $\OPT$, since $\OPT$ is an integer) and $\mathrm{hi}=\lceil 2U\rceil$. By Lemma~\ref{lem:FFbasic}(v), $\mathrm{FF}(\mathrm{lo})$ fails; by Theorem~\ref{thm:MF} below and $2U\ge\rho\,\OPT$ (since $\rho\le2$), $\mathrm{FF}(\mathrm{hi})$ succeeds. While $\mathrm{hi}-\mathrm{lo}>1$, let $\mathrm{mid}=\lfloor(\mathrm{lo}+\mathrm{hi})/2\rfloor$ and run $\mathrm{FF}(\mathrm{mid})$; if it succeeds set $\mathrm{hi}=\mathrm{mid}$, and otherwise set $\mathrm{lo}=\mathrm{mid}$. Return the solution of $\mathrm{FF}(\mathrm{hi})$.

\subsection{Analysis}

Throughout this subsection, consider a run of $\mathrm{FF}(T)$ with $T\ge\OPT$ that fails at job $j$. By Lemma~\ref{lem:FFbasic}(iii) we may replace the instance by $I_j$; hence we assume that $\mathrm{FF}(T)$ fails at the \emph{last} job $n$, that $n\ge k+1$, and that all $k$ flow shops are nonempty when job $n$ is considered (Lemma~\ref{lem:FFbasic}(ii)). Let $a_1<a_2<\dots<a_k$ be the leading jobs of flow shops $1,\dots,k$ in this run; note that $a_1=1$ and $a_\ell\ge\ell$. Fix an optimal solution $\pi^*$ in which every flow shop is nonempty (Lemma~\ref{lem:nonempty}), and let $M_1\ge M_2\ge\dots\ge M_k$ be the maximal processing times of its flow shops, sorted in non-increasing order. By~\eqref{eq:sumLB},
\begin{equation}\label{eq:MFopt}
k\,\OPT\ge P(J)+(m-1)\sum_{\ell=1}^kM_\ell .
\end{equation}

The heart of the analysis is a comparison between the leading jobs of $\mathrm{FF}(T)$ and those of the optimal solution. If $\mathrm{FF}(T)$ uses leading jobs that are not longer than those of $\pi^*$, then it pays the bottleneck term no more than the optimal solution does, and the analysis reduces to a load-balancing argument. The next lemma shows that this is the case unless $T$ is close to $\OPT$.

\begin{lemma}\label{lem:domination}
Either $p_{a_\ell}\le M_\ell$ for every $\ell\in[k]$, or there is $\ell\in\{3,\dots,k\}$ with
\[
T-\OPT<\frac{\ell-2}{\ell-1}\,p_{a_\ell}\le\frac{\ell-2}{(\ell-1)(m+1)}\,\OPT .
\]
\end{lemma}
\begin{proof}
We have $p_{a_1}=p_1=M_1$. Suppose that the first claim fails, and let $\ell\ge2$ be the smallest index with $p_{a_\ell}>M_\ell$; thus $p_{a_i}\le M_i$ for every $i<\ell$.

\emph{The jobs $1,\dots,a_\ell$ lie in $\ell-1$ flow shops of $\pi^*$.} For $i<\ell$ we have $M_i\ge p_{a_i}\ge p_{a_\ell}$, whereas for $i\ge\ell$ we have $M_i\le M_\ell<p_{a_\ell}$. Every job $j\le a_\ell$ satisfies $p_j\ge p_{a_\ell}$, so it cannot belong to a flow shop whose maximal processing time is $M_i$ with $i\ge\ell$. Hence the jobs $1,\dots,a_\ell$ lie in the set $Q$ of $\ell-1$ flow shops of $\pi^*$ with maximal processing times $M_1,\dots,M_{\ell-1}$. Summing the makespans of the flow shops in $Q$,
\begin{equation}\label{eq:domQ}
(\ell-1)\,\OPT\ \ge\ P(\{1,\dots,a_\ell\})+(m-1)\sum_{i<\ell}M_i .
\end{equation}

\emph{The run of $\mathrm{FF}(T)$.} When job $a_\ell$ is considered, flow shops $1,\dots,\ell-1$ hold exactly the jobs $1,\dots,a_\ell-1$ (by Lemma~\ref{lem:FFbasic}(i), since $a_\ell$ opens flow shop $\ell$), and $a_\ell$ fits into none of them. By Lemma~\ref{lem:FFbasic}(i), adding $a_\ell$ to flow shop $i<\ell$ would increase its makespan by $p_{a_\ell}$, so $\Cmax(J_i)+p_{a_\ell}>T$ for every $i<\ell$. Summing,
\[
P(\{1,\dots,a_\ell-1\})+(m-1)\sum_{i<\ell}p_{a_i}+(\ell-1)p_{a_\ell}>(\ell-1)T .
\]
Using $p_{a_i}\le M_i$ for $i<\ell$ and subtracting~\eqref{eq:domQ}, we obtain $(\ell-2)p_{a_\ell}>(\ell-1)(T-\OPT)$. For $\ell=2$ this contradicts $T\ge\OPT$; hence $\ell\ge3$, and $T-\OPT<\frac{\ell-2}{\ell-1}p_{a_\ell}$.

Finally, the $a_\ell\ge\ell$ jobs $1,\dots,a_\ell$ lie in $\ell-1$ flow shops of $\pi^*$, so some flow shop holds two of them. Both have processing time at least $p_{a_\ell}$, so $\OPT\ge mp_{a_\ell}+p_{a_\ell}=(m+1)p_{a_\ell}$.
\end{proof}

\begin{lemma}\label{lem:MFcount}
If $p_{a_\ell}\le M_\ell$ for every $\ell\in[k]$, then $T-\OPT<\bigl(1-\frac1k\bigr)p_n$.
\end{lemma}
\begin{proof}
Job $n$ fits into none of the $k$ flow shops, and by Lemma~\ref{lem:FFbasic}(i) adding it would increase the makespan of each by $p_n$. Hence $\Cmax(J_\ell)+p_n>T$ for every $\ell$, and summing,
\[
P(J)-p_n+(m-1)\sum_{\ell=1}^kp_{a_\ell}+kp_n>kT .
\]
By~\eqref{eq:MFopt} and $\sum_\ell p_{a_\ell}\le\sum_\ell M_\ell$, we have $P(J)+(m-1)\sum_\ell p_{a_\ell}\le k\,\OPT$. Subtracting gives $(k-1)p_n>k(T-\OPT)$.
\end{proof}

For $k=2$ we also need the following analogue of Proposition~\ref{prop:H2opt} and Lemma~\ref{lem:twojobs}.

\begin{lemma}\label{lem:MFtwo}
Let $k=2$. If $\OPT<(m+2)\pmin$, then $\mathrm{FF}(T)$ succeeds for every $T\ge\OPT$.
\end{lemma}
\begin{proof}
A flow shop with three jobs has makespan at least $(m+2)\pmin>\OPT$, so every flow shop of an optimal solution holds at most two jobs and $n\le4$. If $n\le2$, $\mathrm{FF}(T)$ succeeds by Lemma~\ref{lem:FFbasic}(ii). Throughout, $\mathrm{FF}(T)$ places job $1$ on flow shop $1$, and a job that is not placed on flow shop $1$ goes to flow shop $2$ if it fits there.

\emph{Case $n=3$.} An optimal solution consists of a pair and a single job, so $\OPT=\min\{mp_1+p_3,\ \max\{mp_1,\ mp_2+p_3\}\}$; the pairing $\{1,2\},\{3\}$ is never better than $\{1,3\},\{2\}$. If job $2$ fits on flow shop $1$, then job $3$ fits on flow shop $1$ or on the empty flow shop $2$. Otherwise job $2$ opens flow shop $2$, and job $3$ fails only if $mp_1+p_3>T$ and $mp_2+p_3>T$. The first inequality and $T\ge\OPT$ imply $\OPT=\max\{mp_1,mp_2+p_3\}\ge mp_2+p_3$, which contradicts the second.

\emph{Case $n=4$.} Every flow shop of an optimal solution holds exactly two jobs. The pairing $\{1,2\},\{3,4\}$ has makespan at least $mp_1+p_2$, which is at least the makespan $mp_1+p_3$ of the pairing $\{1,3\},\{2,4\}$ (note $mp_2+p_4\le mp_1+p_3$). Hence $\OPT=\min\{mp_1+p_3,\ \max\{mp_1+p_4,\ mp_2+p_3\}\}$.
\begin{itemize}
\item If job $2$ fits on flow shop $1$, then job $3$ is placed on flow shop $1$ or opens flow shop $2$. In the first case job $4$ fits on flow shop $1$ or on the empty flow shop $2$. In the second case job $4$ fits on flow shop $2$, since $mp_3+p_4\le mp_1+p_2\le T$.
\item If job $2$ does not fit on flow shop $1$, it opens flow shop $2$. If job $3$ fits on flow shop $1$, then job $4$ fits on flow shop $1$ or on flow shop $2$, since $mp_2+p_4\le mp_1+p_3\le T$. If job $3$ does not fit on flow shop $1$, then $mp_1+p_3>T\ge\OPT$, so $\OPT=\max\{mp_1+p_4,mp_2+p_3\}$. Hence job $3$ fits on flow shop $2$ (as $mp_2+p_3\le\OPT\le T$), and then job $4$ fits on flow shop $1$ (as $mp_1+p_4\le\OPT\le T$).
\end{itemize}
In all cases $\mathrm{FF}(T)$ succeeds.
\end{proof}

\begin{theorem}\label{thm:MF}
Let
\[
\rho_{k,m}=\begin{cases}1+\dfrac{1}{2(m+2)}, & k=2,\\[2ex] 1+\dfrac1{m+1}\Bigl(1-\dfrac1k\Bigr), & k\ge3.\end{cases}
\]
For every instance and every $T\ge\rho_{k,m}\OPT$, $\mathrm{FF}(T)$ succeeds. Consequently, algorithm MF is a $\rho_{k,m}$-approximation algorithm with running time $O(n\log n+nk\log(mP(J)))$.
\end{theorem}
\begin{proof}
Suppose that $\mathrm{FF}(T)$ fails for some $T\ge\rho_{k,m}\OPT$. By Lemma~\ref{lem:FFbasic}(iii), we may assume that it fails at the last job $n$; this does not increase $\OPT$, so $T\ge\rho_{k,m}\OPT$ still holds, and $T\ge\OPT$. We apply Lemma~\ref{lem:domination}.

If its second alternative in Lemma~\ref{lem:domination} holds, then $k\ge3$ and
\[
T<\Bigl(1+\frac{k-2}{(k-1)(m+1)}\Bigr)\OPT\le\Bigl(1+\frac{k-1}{k(m+1)}\Bigr)\OPT=\rho_{k,m}\OPT,
\]
where we used $(k-2)k\le(k-1)^2$; this is a contradiction.

Otherwise, Lemma~\ref{lem:MFcount} gives $T<\OPT+\bigl(1-\frac1k\bigr)p_n$. Since $n\ge k+1$, some flow shop of $\pi^*$ holds two jobs, so $\OPT\ge(m+1)p_n$. For $k\ge3$ this yields $T < OPT+\bigl(1-\frac1k\bigr)\frac{OPT}{m+2}<\rho_{k,m}\OPT$, a contradiction. For $k=2$: if $\OPT\ge(m+2)p_n$, then $T<\OPT+\frac{p_n}2\le\bigl(1+\frac1{2(m+2)}\bigr)\OPT=\rho_{k,m}\OPT$, a contradiction; and if $\OPT<(m+2)p_n=(m+2)\pmin$, then $\mathrm{FF}(T)$ succeeds by Lemma~\ref{lem:MFtwo}, again a contradiction.

\emph{Correctness of MF.} The procedure maintains that $\mathrm{FF}(\mathrm{lo})$ fails and $\mathrm{FF}(\mathrm{hi})$ succeeds; at the start, this holds by Lemma~\ref{lem:FFbasic}(v) and by the first part of the theorem, since $\mathrm{hi}\ge2U\ge2\,\OPT\ge\rho_{k,m}\OPT$. At the end, $\mathrm{hi}=\mathrm{lo}+1$ and $\mathrm{FF}(\mathrm{lo})$ fails. By the first part, $\mathrm{lo}<\rho_{k,m}\OPT$. By Lemma~\ref{lem:FFbasic}(iv), $\mathrm{FF}(\lfloor\rho_{k,m}\OPT\rfloor)$ behaves as $\mathrm{FF}(\rho_{k,m}\OPT)$ and succeeds, so $\mathrm{lo}\ne\lfloor\rho_{k,m}\OPT\rfloor$. Since $\mathrm{lo}$ is an integer, $\mathrm{lo}\le\lfloor\rho_{k,m}\OPT\rfloor-1$, and the returned solution has makespan at most $\mathrm{hi}\le\lfloor\rho_{k,m}\OPT\rfloor\le\rho_{k,m}\OPT$.

\emph{Running time.} Sorting takes $O(n\log n)$ time and $H_2$ takes $O(n\log n)$ time. Each run of $\mathrm{FF}(T)$ takes $O(nk)$ time, by maintaining the load and the leading job of every flow shop. Every flow shop of every solution has makespan at most $P(J)+(m-1)\pmax\le mP(J)$, so $U\le mP(J)$ and the bisection performs $O(\log(mP(J)))$ runs.
\end{proof}

\paragraph{Discussion.}
For $k=2$, the bound of Theorem~\ref{thm:MF} coincides with that of the enumeration algorithm (Theorem~\ref{thm:enumC}), and for $k\ge3$ it is only slightly weaker ($m+1$ instead of $m+2$ in the denominator), while the running time is polynomial in $k$. For every $m\ge2$ it is strictly smaller than the bound $1+\bigl(1-\frac1m\bigr)\bigl(1-\frac1k\bigr)$ of the LPT list scheduling algorithms, since $\frac1{m+1}<1-\frac1m$ for $m\ge2$, and, like the enumeration bound, it tends to $1$ as $m\to\infty$. 

\subsection{A lower bound}

The following family shows that the ratio of MF is $1+\Theta(1/m)$, so that the order of the bounds in Theorem~\ref{thm:MF} cannot be improved. The lower bound holds regardless of how the target is searched for: on these instances, \emph{every} successful run of $\mathrm{FF}(T)$ returns a solution that is a factor $1+\frac1{3m+5}$ away from the optimum.

\begin{proposition}\label{prop:MFlb}
For every $k\ge2$ and $m\ge1$, there is an instance on which, for every target $T$, $\mathrm{FF}(T)$ either fails or returns a solution of makespan at least $\bigl(1+\frac1{3m+5}\bigr)\OPT$. In particular, the approximation ratio of MF is at least $1+\frac1{3m+5}$.
\end{proposition}
\begin{proof}
The instance consists of $k-2$ \emph{blocking} jobs of length $G=3m+5$, one job of length $A=3m+1$, two jobs of length $B=3m$, and three jobs of length $D=2m$. Let $\Theta=mG=3m^2+5m$.

\emph{$\OPT=\Theta$.} Placing each blocking job alone, jobs of lengths $\{A,D,D\}$ on one flow shop and of lengths $\{B,B,D\}$ on the last one gives makespans of $mG=\Theta$, $mA+4m=3m^2+5m=\Theta$ and $(m+1)B+D=3m^2+5m=\Theta$. Conversely, if $k\ge3$, then $\OPT\ge m\pmax=\Theta$. If $k=2$, consider the flow shop that holds job $A$. If it also holds both jobs of length $B$, its makespan is at least $mA+2B=3m^2+7m$. If it holds no job of length $B$, then the other flow shop has makespan at least $(m+1)B=3m^2+3m$, and adding to it at least two of the three jobs of length $D$ gives at least $3m^2+7m$, while adding at most one leaves at least two of them with $A$, giving at least $mA+4m=\Theta$. If it holds exactly one job of length $B$, its makespan is at least $mA+B=3m^2+4m$; adding a job of length $D$ gives at least $3m^2+6m$, and otherwise the other flow shop holds $B$ and all three jobs of length $D$, with makespan $3m^2+6m$. In all cases the makespan is at least $\Theta$.

\emph{$\mathrm{FF}(T)$ fails for $\Theta\le T<\Theta+m$.} Every blocking job opens its own flow shop, since adding any job to a blocking job gives makespan at least $\Theta+2m>T$; for the same reason, no later job is placed on these flow shops. Job $A$ opens the next flow shop, and the first job of length $B$ joins it, since $mA+B=3m^2+4m\le\Theta$. The second job of length $B$ does not fit there ($mA+2B=\Theta+2m$) and opens the last flow shop. The first two jobs of length $D$ do not fit on the flow shop of $A$ ($mA+B+D=\Theta+m>T$), and are placed on the last flow shop, which reaches $mB+2D=3m^2+4m$. The third job of length $D$ fits on neither flow shop, since $mA+B+D=mB+3D=\Theta+m>T$, so $\mathrm{FF}(T)$ fails. For $T<\Theta$, $\mathrm{FF}(T)$ fails by Lemma~\ref{lem:FFbasic}(v).

\emph{Every successful run has makespan at least $\Theta+m$.} Let $T\ge\Theta$ be such that $\mathrm{FF}(T)$ succeeds. If some blocking job shares its flow shop with another job, the makespan is at least $\Theta+2m$. Otherwise, as above, $A$ and the first job of length $B$ share a flow shop, since $mA+B\le\Theta\le T$ and the blocking flow shops are not used. If this flow shop receives a further job, its makespan is at least $mA+B+D=\Theta+m$. Otherwise, the remaining jobs $B,D,D,D$ are all on the last flow shop, whose makespan is $mB+3D=\Theta+m$.

Hence every successful run returns makespan at least $\Theta+m$, and the ratio is at least $\frac{\Theta+m}{\Theta}=1+\frac{1}{3m+5}$.
\end{proof}


\section{Computational experiments}\label{sec:experiments}

We complement the worst-case analysis with an experimental study on randomly generated instances. Its purpose is to compare the algorithms on typical rather than worst-case instances, to see how their performance depends on $k$, $m$, $n$ and the distribution of processing times, and to check whether the trends predicted by the analysis also appear on average.

\subsection{Setup}

\paragraph{Algorithms.} We implemented all algorithms in C++ (compiled with \texttt{g++ -O2}): the six list scheduling algorithms $H_1,\dots,H_6$ of Sections~\ref{sec:arbitrary} and~\ref{sec:LPT}; enumeration of the leading jobs combined with makespan balancing (\emph{Enum-MB}, Theorem~\ref{thm:enumC}) and with load balancing (\emph{Enum-LB}, Theorem~\ref{thm:enumL}); and the MULTIFIT-type algorithm \emph{MF} of Section~\ref{sec:multifit}, whose bisection uses the makespan of $H_2$ as the initial upper bound. In our implementation, MF returns the best solution found by any successful run of $\mathrm{FF}(T)$ during the bisection; this is never worse than the solution of the last run, so the guarantee of Theorem~\ref{thm:MF} still applies. For $H_1$, $H_3$ and $H_4$, the list is the order in which the jobs are generated.

\paragraph{Optimal values.} We computed optimal values with the CP-SAT solver of Google OR-Tools (version 9.15), applied to the following mixed integer linear programming (MILP) formulation. A binary variable $x_{j\ell}$ equals $1$ if job $j$ is assigned to flow shop $\ell$, a continuous variable $y_\ell\ge0$ represents the maximal processing time of flow shop $\ell$, and $C$ is the makespan:
\begin{align}
\min\ \ & C \notag\\
\text{s.t.}\ \ & \textstyle\sum_{\ell\in[k]}x_{j\ell}=1 && j\in J, \label{milp:assign}\\
& y_\ell\ge p_j\,x_{j\ell} && j\in J,\ \ell\in[k], \label{milp:max}\\
& \textstyle\sum_{j\in J}p_j\,x_{j\ell}+(m-1)\,y_\ell\le C && \ell\in[k], \label{milp:makespan}\\
& \textstyle\sum_{j\in J}x_{j\ell}\ge1 && \ell\in[k], \label{milp:nonempty}\\
& y_1\ge y_2\ge\dots\ge y_k,\qquad x_{11}=1, && \label{milp:sym}\\
& x_{j\ell}\in\{0,1\},\quad y_\ell\ge0 && j\in J,\ \ell\in[k]. \notag
\end{align}
Constraints~\eqref{milp:assign} assign every job to exactly one flow shop. Constraints~\eqref{milp:max} force $y_\ell$ to be at least the processing time of every job assigned to flow shop $\ell$; if $x_{j\ell}=0$, the constraint reduces to $y_\ell\ge0$, so no big-$M$ constant is needed. Since the objective minimizes $C$ and $y_\ell$ appears in~\eqref{milp:makespan} with a positive coefficient, there is an optimal solution in which $y_\ell=\pmax(J_\ell)$, so that~\eqref{milp:makespan} expresses $\Cmax(J_\ell)\le C$ by~\eqref{eq:pfs}. Constraints~\eqref{milp:nonempty} and~\eqref{milp:sym} are optional and break symmetry: by Lemma~\ref{lem:nonempty} we may require every flow shop to be nonempty, we may number the flow shops in non-increasing order of their maximal processing times, and the longest job, job $1$, may then be placed on flow shop $1$.

In addition, we imposed the best heuristic value as an upper bound on $C$, and we added the aggregated constraint $k\,C\ge P(J)+(m-1)\sum_{\ell \in [k]}y_\ell$. This constraint is the sum of the constraints~\eqref{milp:makespan} over $\ell\in[k]$, so it is redundant both for the integer program and for its linear relaxation. We nevertheless include it because it markedly speeds up CP-SAT, whose propagation acts on individual constraints: in preliminary runs on instances with $k=10$ and $m\ge2$, the solver often did not prove optimality within $30$ seconds without it, whereas with it most of these instances were solved to proven optimality within a few seconds. The solver was run with two threads and a time limit of $30$ seconds ($10$ seconds for $k=10$). Our implementation states~\eqref{milp:max} as the equivalent conditional constraint ``$y_\ell\ge p_j$ if $x_{j\ell}=1$'', which CP-SAT supports directly; both versions have the same set of feasible assignments and the same optimal value.

\paragraph{Instances.} We generated instances with $k\in\{2,3,5,10\}$ flow shops, $m\in\{1,2,5,10,20\}$ machines per flow shop and $n\in\{20,50,100\}$ jobs, with integer processing times drawn from one of three distributions:
\begin{itemize}
\item \emph{uniform}: $p_j\sim U[1,100]$;
\item \emph{near-equal}: $p_j\sim U[50,100]$, in which all jobs are long and an optimal solution often places few jobs on each flow shop;
\item \emph{bimodal}: with probability $0.2$, $p_j\sim U[50,100]$ (a long job), and otherwise $p_j\sim U[1,20]$ (a short job), which mimics the tension between the load and bottleneck terms.
\end{itemize}
For each of the $4\cdot5\cdot3\cdot3=180$ combinations we generated $10$ instances, $1800$ in total. Enumeration was run for $k\le5$ only, since for $k=10$ and $n=100$ it would require $\binom{99}{9}\approx1.7\cdot10^{12}$ subproblems.

CP-SAT proved optimality for $1661$ of the $1800$ instances ($92.3\%$), with a mean solution time of $1.6$ seconds. The remaining $139$ instances are $11$ instances with $k=5$ and $128$ instances with $k=10$ and $m\ge2$ (with one exception), on which the solver reached its time limit. Tables~\ref{tab:exp_m}--\ref{tab:exp_opt} and Figure~\ref{fig:exp} report results for the instances with a proven optimum, so all gaps are exact; we comment on the remaining instances at the end of this section. For an algorithm with makespan $z$, we report the relative gap $100(z/\OPT-1)$, in percent. Running times exclude the common $O(n\log n)$ sorting step.

\subsection{Results}

\begin{table}[ht]\centering\scriptsize\setlength{\tabcolsep}{3pt}
\begin{tabular}{@{}lrrrrrrrrr@{}}\toprule
$m$ & \# & $H_1$ & $H_3$ & $H_4$ & $H_2$ & $H_5{=}H_6$ & Enum-LB & Enum-MB & MF\\\midrule
1 & 270 & 5.53 (48.75) & 5.53 (48.75) & 5.53 (48.75) & 0.51 (6.86) & 0.51 (6.86) & 0.07 (1.40) & 0.07 (1.40) & 0.27 (3.95)\\
2 & 265 & 6.23 (54.50) & 5.83 (51.50) & 6.27 (60.00) & 2.97 (23.50) & 2.15 (7.83) & 2.14 (23.00) & 0.16 (1.62) & 0.39 (4.80)\\
5 & 266 & 7.96 (23.70) & 6.06 (20.37) & 7.52 (30.22) & 6.32 (23.70) & 4.56 (13.18) & 5.05 (22.59) & 0.15 (1.71) & 0.19 (2.48)\\
10 & 268 & 8.32 (21.72) & 5.35 (17.11) & 7.80 (27.04) & 7.51 (20.17) & 5.55 (14.75) & 6.52 (19.05) & 0.10 (1.11) & 0.10 (2.31)\\
20 & 270 & 7.99 (20.76) & 4.27 (9.66) & 7.16 (18.57) & 7.70 (19.31) & 5.67 (14.17) & 7.08 (19.26) & 0.06 (0.72) & 0.04 (0.63)\\
\midrule All & 1339 & 7.21 (54.50) & 5.40 (51.50) & 6.86 (60.00) & 5.00 (23.70) & 3.69 (14.75) & 4.17 (23.00) & 0.11 (1.71) & 0.20 (4.80)\\
\bottomrule\end{tabular}
\caption{Mean (maximum) relative gap to the optimum, in \%, by the number $m$ of machines per flow shop, for the instances with $k\le5$ whose optimum was proven by CP-SAT.}\label{tab:exp_m}
\end{table}

\begin{table}[ht]\centering\scriptsize\setlength{\tabcolsep}{3pt}
\begin{tabular}{@{}lrrrrrrrrr@{}}\toprule
$k$ & \# & $H_1$ & $H_3$ & $H_4$ & $H_2$ & $H_5{=}H_6$ & Enum-LB & Enum-MB & MF\\\midrule
2 & 450 & 4.25 (23.70) & 3.22 (20.37) & 3.95 (24.44) & 3.34 (23.70) & 2.62 (11.70) & 3.10 (22.59) & 0.07 (1.02) & 0.07 (1.36)\\
3 & 450 & 7.14 (42.61) & 5.27 (42.61) & 6.63 (42.61) & 5.47 (19.31) & 4.14 (12.66) & 4.46 (19.26) & 0.12 (1.71) & 0.27 (4.80)\\
5 & 439 & 10.30 (54.50) & 7.77 (51.50) & 10.07 (60.00) & 6.22 (23.50) & 4.32 (14.75) & 4.99 (23.00) & 0.14 (1.62) & 0.26 (4.07)\\
10 & 322 & 11.55 (64.08) & 9.89 (64.08) & 12.46 (64.08) & 3.83 (20.91) & 1.51 (10.85) & -- & -- & 0.06 (1.69)\\
\midrule All & 1661 & 8.05 (64.08) & 6.27 (64.08) & 7.94 (64.08) & 4.77 (23.70) & 3.27 (14.75) & 4.17 (23.00) & 0.11 (1.71) & 0.17 (4.80)\\
\bottomrule\end{tabular}
\caption{Mean (maximum) relative gap to the optimum, in \%, by the number $k$ of flow shops, for the instances whose optimum was proven by CP-SAT. Enumeration is not run for $k=10$.}\label{tab:exp_k}
\end{table}

\begin{table}[ht]\centering\scriptsize\setlength{\tabcolsep}{3pt}
\begin{tabular}{@{}lrrrrrrrrr@{}}\toprule
Distribution & \# & $H_1$ & $H_3$ & $H_4$ & $H_2$ & $H_5{=}H_6$ & Enum-LB & Enum-MB & MF\\\midrule
bimodal & 450 & 9.23 (54.50) & 6.83 (51.50) & 8.84 (60.00) & 5.78 (23.70) & 3.55 (14.75) & 5.46 (23.00) & 0.03 (1.11) & 0.02 (2.31)\\
near-equal & 439 & 5.06 (15.74) & 3.98 (19.54) & 4.84 (21.62) & 3.86 (13.53) & 3.47 (12.03) & 2.37 (11.42) & 0.22 (1.71) & 0.49 (4.80)\\
uniform & 450 & 7.28 (29.90) & 5.37 (29.90) & 6.84 (29.90) & 5.33 (17.38) & 4.05 (14.17) & 4.64 (15.58) & 0.07 (1.43) & 0.09 (2.94)\\
\midrule All & 1339 & 7.21 (54.50) & 5.40 (51.50) & 6.86 (60.00) & 5.00 (23.70) & 3.69 (14.75) & 4.17 (23.00) & 0.11 (1.71) & 0.20 (4.80)\\
\bottomrule\end{tabular}
\caption{Mean (maximum) relative gap to the optimum, in \%, by the distribution of processing times, for the instances with $k\le5$ whose optimum was proven by CP-SAT.}\label{tab:exp_dist}
\end{table}

\begin{table}[ht]\centering\small
\begin{tabular}{@{}lrrrrr@{}}\toprule
Algorithm & \# runs & optimal (\%) & gap $\le1\%$ (\%) & mean time & max time\\\midrule
$H_1$ & 1661 & 2.3 & 7.8 & 1.8\,$\mu$s & 25.1\,$\mu$s\\
$H_3$ & 1661 & 3.1 & 9.4 & 0.9\,$\mu$s & 19.3\,$\mu$s\\
$H_4$ & 1661 & 3.0 & 8.2 & 1.0\,$\mu$s & 12.6\,$\mu$s\\
$H_2$ & 1661 & 17.0 & 28.1 & 0.7\,$\mu$s & 18.2\,$\mu$s\\
$H_5{=}H_6$ & 1661 & 25.9 & 37.7 & 0.8\,$\mu$s & 18.8\,$\mu$s\\
Enum-LB & 1339 & 19.3 & 32.3 & 189.2\,ms & 1.90\,s\\
Enum-MB & 1339 & 62.7 & 99.3 & 188.6\,ms & 1.90\,s\\
MF & 1661 & 70.7 & 95.5 & 3.2\,$\mu$s & 44.6\,$\mu$s\\
\bottomrule\end{tabular}
\caption{Share of instances solved optimally or within $1\%$ of the optimum, and running times (C++, single thread).}\label{tab:exp_opt}
\end{table}

\begin{figure}[ht]
\centering
\includegraphics[width=\textwidth]{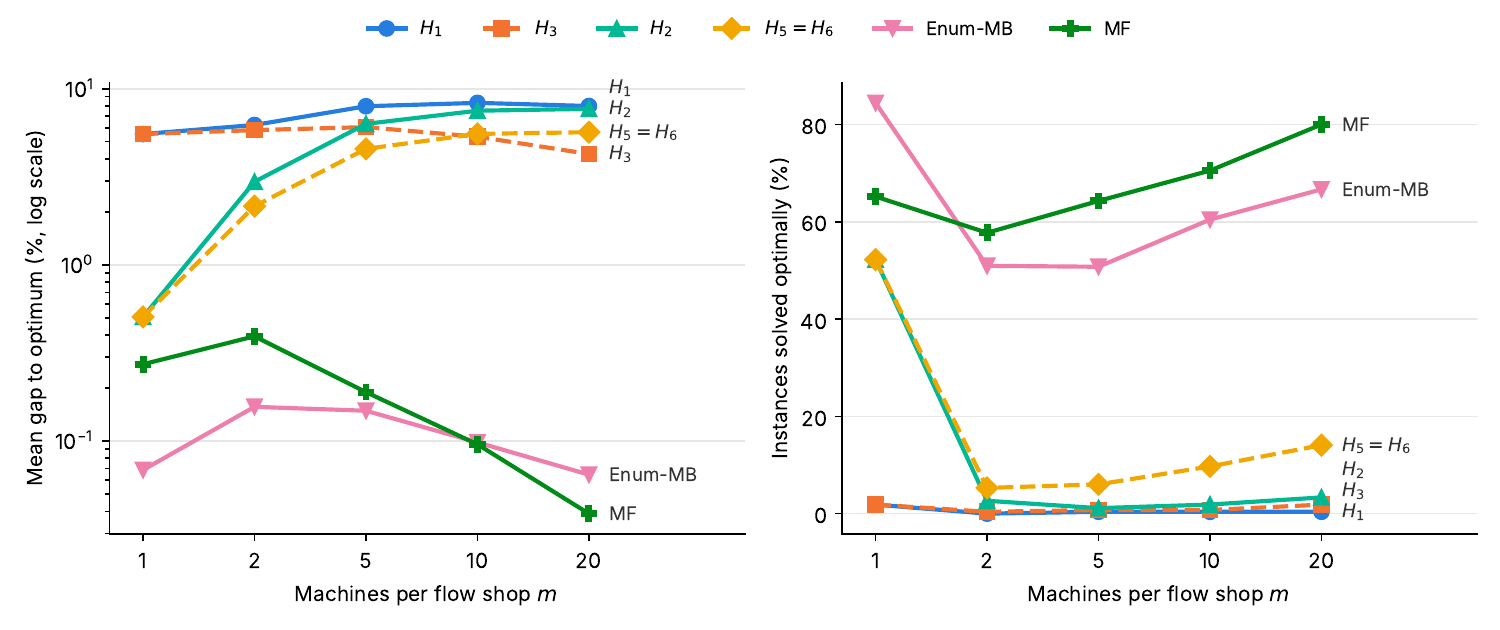}
\caption{Mean relative gap to the optimum (left, logarithmic scale) and share of instances solved optimally (right), as a function of the number $m$ of machines per flow shop, for the instances with $k\le5$ and a proven optimum. $H_4$ is omitted, since it is almost indistinguishable from $H_1$; the values are given in Table~\ref{tab:exp_m}.}
\label{fig:exp}
\end{figure}

\paragraph{Arbitrary ordering.} The three rules with arbitrary ordering perform poorly: their mean gap is between $5\%$ and $8\%$, and their maximum gap reaches $64\%$ (Table~\ref{tab:exp_k}). The worst instances have $k=10$ and bimodal processing times, where long jobs that appear late in the list are placed on flow shops that are already loaded. Among the three rules, $H_3$ (least resulting makespan) is consistently the best. Its advantage grows with $m$: its mean gap decreases from $5.5\%$ for $m=1$ to $4.3\%$ for $m=20$, whereas the gaps of $H_1$ and $H_4$ increase to about $7$--$8\%$ (Table~\ref{tab:exp_m}). This agrees with the analysis: $H_3$ is the only rule with arbitrary ordering that accounts for the increase of the bottleneck term when a job becomes the longest job on its flow shop. In the worst case, $H_4$ is the weakest of the three (maximum gap $60\%$ versus $54.5\%$ for $H_1$ among the instances with $k\le5$), in line with Theorem~\ref{thm:H4} and Proposition~\ref{prop:H4lb}.

\paragraph{LPT ordering.} For $m=1$, where all three rules coincide with Graham's LPT algorithm, the mean gap of the LPT algorithms is only $0.5\%$. As $m$ grows, however, their performance deteriorates markedly: the mean gap of $H_2$ grows to $7.7\%$ and that of $H_5=H_6$ to $5.7\%$ for $m=20$, and the share of instances that they solve optimally drops from about $50\%$ to below $15\%$ (Figure~\ref{fig:exp}). This is the average-case counterpart of the observation that the benefit of LPT vanishes as $m\to\infty$ (Theorems~\ref{thm:LPTupper} and~\ref{thm:LPTlower}). $H_5$ and $H_6$ produced identical solutions on all $1800$ instances, as predicted by Lemma~\ref{lem:H5H6}, and they outperform $H_2$: over all instances, $H_5$ is better than $H_2$ on $1117$ instances, equal on $653$, and worse on only $30$.

\paragraph{Enumeration.} Combined with makespan balancing, enumeration of the leading jobs is very effective: Enum-MB has a mean gap of $0.11\%$ and a maximum gap of $1.71\%$, it solves $62.7\%$ of the instances optimally and $99.3\%$ of them within $1\%$ of the optimum (Table~\ref{tab:exp_opt}). Combined with load balancing, enumeration is hardly better than plain LPT list scheduling: Enum-LB has a mean gap of $4.17\%$, compared with $5.00\%$ for $H_2$, and its gap also grows with $m$. This confirms, on average, the conclusion of Theorem~\ref{thm:enumL}: balancing loads ignores the bottleneck term, and enumerating the leading jobs cannot compensate for this. The price of enumeration is its running time, which reaches almost $2$ seconds for $k=5$ and $n=100$ and grows as $n^k$.

\paragraph{The MULTIFIT-type algorithm.} MF is the best algorithm overall. On all instances with a proven optimum, its mean gap is $0.17\%$ and its maximum gap is $4.80\%$. It solves $70.7\%$ of the instances optimally, more than Enum-MB, and $95.5\%$ of them within $1\%$ of the optimum, while running in a few microseconds. Its mean gap decreases with $m$, from $0.27\%$ for $m=1$ to $0.04\%$ for $m=20$, in agreement with Theorem~\ref{thm:MF}, whose bound also tends to $1$ as $m\to\infty$. MF remains equally good for $k=10$ (mean gap $0.06\%$), where enumeration is not applicable. Its weakest case is the near-equal distribution (mean gap $0.49\%$, maximum $4.80\%$). In these instances an optimal solution places few jobs on each flow shop, which is the two-job regime $\OPT<(m+2)\pmin$ that the analysis of MF for $k\ge3$ does not fully exploit (Section~\ref{sec:multifit}). On the instances with $k\le5$, MF and Enum-MB complement each other: MF is better on $251$ instances, equal on $809$, and worse on $279$. Taking the better of the two solutions reduces the mean gap to $0.07\%$ and the maximum gap to $1.62\%$.

\paragraph{Instances without a proven optimum.} On the $139$ instances for which CP-SAT did not prove optimality, we compare the algorithms with the best solution found by the solver, which is an upper bound on the optimum. MF matches this solution on $56.8\%$ of these instances and is on average only $0.25\%$ above it, compared with $6.20\%$ for $H_5=H_6$ and $7.76\%$ for $H_2$. Hence the conclusions above also hold for the harder instances with $k=10$ and $m\ge2$.

\paragraph{Consistency with the worst-case bounds and the role of the target search.} On every instance with a proven optimum, the ratios of MF and Enum-MB respect the bounds of Theorems~\ref{thm:MF} and~\ref{thm:enumC}, and Enum-MB is never worse than $H_5$, as it must be. Finally, the lower bound $\max\{LB_1,LB_2,LB_3\}$ of Lemma~\ref{lem:LB} is on average $6.8\%$ below the optimum. This explains why the fixed-threshold variant discussed at the beginning of Section~\ref{sec:multifit} is not sufficient: a weak threshold leads the algorithm to separate long jobs that should share a flow shop, and searching for the target value is essential.

\paragraph{Summary.} On random instances, all algorithms perform much better than their worst-case bounds suggest, but the ranking agrees with the analysis. Among the list scheduling algorithms, LPT ordering combined with the \LR\ or \LC\ rule is the best choice, but its quality degrades as $m$ grows. Enumeration with makespan balancing and the MULTIFIT-type algorithm are both within a fraction of a percent of the optimum on average, and MF achieves this in microseconds and for every $k$. For practical use, we therefore recommend MF, possibly combined with Enum-MB when $k$ is small.

\section{Concluding remarks}\label{sec:conclusion}

We studied the distributed proportionate flow shop problem, in which the sequencing layer of the distributed permutation flow shop disappears and the assignment layer can be analyzed exactly. The problem generalizes $P\,||\,\Cmax$ and is NP-hard for every fixed $m$. Graham's bound $2-\frac1k$ for list scheduling survives for every $m$ when jobs are assigned by load or by resulting makespan, but not when they are assigned by current makespan. LPT ordering improves all three rules to $1+\bigl(1-\frac1m\bigr)\bigl(1-\frac1k\bigr)$, but this gain vanishes as $m\to\infty$. Enumerating the leading jobs and balancing current makespans within each subproblem yields a ratio of $1+\frac1{m+2}\bigl(1-\frac1k\bigr)$, which improves with $m$, and a MULTIFIT-type algorithm achieves a ratio of the same order, $1+O(1/m)$, in time polynomial in $k$. Our experiments show that the same ranking holds on random instances, where the MULTIFIT-type algorithm is the best choice in practice.

Several questions remain open.
\begin{itemize}
\item Closing the gaps between the upper and lower bounds for $H_5=H_6$ when $k\ge3$ (e.g., $[\frac76,\frac{11}8]$ for $k=4$, $m=2$), and for the enumeration algorithm of Theorem~\ref{thm:enumC} (e.g., $[\frac87,\frac76]$ for $k=2$, $m=1$).
\item Approximation schemes. A PTAS is known when $k$ and $m$ are fixed~\cite{TongEtAl2018} and when $m=2$~\cite{DongEtAl2020}, as special cases of results for general parallel flow shops. Whether a PTAS exists for fixed $m\ge3$ when $k$ is part of the input remains open; the proportionate structure suggests extending the approach of Hochbaum and Shmoys~\cite{HochbaumShmoys1987}, in which the bottleneck term is handled by guessing the leading job of each flow shop up to rounding.
\item The exact worst-case ratio of the MULTIFIT-type algorithm of Section~\ref{sec:multifit} for $m\ge2$, which lies between $1+\frac1{3m+5}$ and $1+\frac1{m+1}\bigl(1-\frac1k\bigr)$ (between $1+\frac1{3m+5}$ and $1+\frac1{2m+4}$ for $k=2$), and in particular whether $\mathrm{FF}(T)$ succeeds for every $T\ge\OPT$ when every flow shop of an optimal solution holds at most two jobs, which would improve its ratio for $k\ge3$ to $1+\max\bigl\{\frac1{m+2}(1-\frac1k),\frac{k-2}{(k-1)(m+1)}\bigr\}$.
\end{itemize}

\paragraph{Declaration of generative AI and AI-assisted technologies}
During the preparation of this work, the authors used Claude (Anthropic, Claude Opus 5.5) to fill gaps in results the authors had established in an earlier draft. Specifically, Claude completed the entire analysis for MF presented in Section 7, some of the lower-bound results (Propositions 1 and 3 and Theorem 5), and the optimality proof for the cases in which the heuristics produce solutions with at most two jobs on each flow shop (Proposition 2 and Corollary 1). After completing a first draft, the authors used Claude to polish the entire text, to extract properties common to several proofs into standalone lemmas, and to develop the final section, which presents the experimental study. The authors independently verified all proofs, reviewed and edited the content as needed, and take full responsibility for the content of the publication.

\end{document}